\documentclass[12pt]{article}

\usepackage[
  a4paper,
  margin=2.5cm
]{geometry}

\usepackage[T1]{fontenc}
\usepackage{newtxtext,newtxmath}

\usepackage{setspace}
\usepackage[switch]{lineno}

\usepackage{amsmath}
\usepackage{bm}

\usepackage{graphicx}
\usepackage{float}

\usepackage{booktabs}
\usepackage{threeparttable}

\usepackage[super,sort&compress]{natbib}

\usepackage[hidelinks]{hyperref}

\usepackage{microtype}
\usepackage{xcolor}

\renewcommand{\figurename}{Fig.}
\renewcommand{\tablename}{Table}

\usepackage{caption}
\usepackage{enumitem}

\begin{document}

% \linenumbers

% ============================================================
% TITLE
% ============================================================

\begin{center}

{\LARGE\bfseries
A shared law of ageing for birth and death
}

\vspace{1em}

Annette Baudisch$^{1,a,*}$,
Paola Vázquez-Castillo$^{1,b}$,
Silvio C. Patricio$^{1,c}$

\vspace{0.75em}

{\small $^{1}$Interdisciplinary Centre on Population Dynamics, University of Southern Denmark, Odense, Denmark}

\end{center}

\begingroup
\renewcommand{\thefootnote}{\alph{footnote}}
\footnotetext[1]{baudisch@biology.sdu.dk; ORCID: 0000-0002-4202-089X}
\footnotetext[2]{pavaz@sdu.dk; ORCID: 0000-0001-9680-4721}
\footnotetext[3]{silca@sam.sdu.dk; ORCID: 0000-0002-1025-5571}
\endgroup

\begingroup
\renewcommand{\thefootnote}{\fnsymbol{footnote}}
\footnotetext[1]{Corresponding author.}
\endgroup

\vspace{1em}

% ============================================================
% SUMMARY PARAGRAPH
% ============================================================

\noindent\textbf{Every organism is born once and dies once. In mammals, adult mortality rises approximately exponentially with age, following the Gompertz law\cite{gompertz1825}, whereas fertility follows a hump-shaped pattern with no comparable regularity\cite{schmertmann2003system}. Yet, as evolutionary forces link these processes\cite{hamilton1966moulding},  should not a regularity in one leave its mark on the other? We argue that a long-standing conceptual mismatch has been hiding a law of birth. By measuring the risk of birth  among those not yet born\cite{baudisch2021born,baudisch2026fertility}, analogous to the risk of death among those still alive, here we show that the birth hazard follows the Gompertz law too. It holds from about age 20 onwards, covering almost nine in ten births. In matched human cohorts, the birth and death hazards rise at nearly the same pace, and in seven wild primates the two largely run in parallel. We derive a formal evolutionary mechanism by which each process sets how fast selection on the other declines with age, favouring shared patterns and paces of birth and death. Shared laws of birth and death may therefore be common throughout the kingdoms of life and may also operate within the body. With birth and death as unifying concepts, our approach offers a template to explore laws of ageing across species and scales. With the Gompertz law of birth, theory gains a second basic regularity it must explain. And shared laws of birth and death suggest shared determinants. Identifying them may reveal targets with high leverage for improving overall human health.}

% ============================================================
% Introduction
% ============================================================

% -------------------------------------------------
\section*{Introduction}
% -------------------------------------------------

Research on ageing has uncovered a wealth of mechanisms, from molecules to whole organisms\cite{lopez2013hallmarks,lopez2023hallmarks}, yet the field still disagrees on its most basic concepts, namely what ageing is, when it starts and how to measure it\cite{cohen2020lack,poganik2023we}, mainly because current theoretical framing does not accommodate the different definitions and measures across the hallmarks of ageing\cite{lopez2023hallmarks}. Theory building relies on recurring patterns, and for ageing one such pattern is well known. Through most of adult life, the risk of dying rises approximately exponentially with age, by about 10\% per year in humans\cite{gompertz1825,patricio2026rhythm}. Though approximate, this Gompertz law holds across human populations, historical periods and many other species\cite{kirkwood2015deciphering}, and thus reflects a pattern conserved by evolution.

Evolutionary theories of ageing rest on the coupling between survival and reproduction\cite{medawar1952unsolved,williams1957pleiotropy,kirkwood1977evolution,lemaitre2024unified}. An organism must survive to reproduce, and survival has evolutionary value while it contributes to reproduction. William D. Hamilton formalised this reciprocity, in which selection on survival at a given age depends on the reproduction still to come, whereas selection on reproduction depends on the chance of surviving to that age\cite{hamilton1966moulding,baudisch2005hamilton}. Survival and reproduction also draw on limited resources, and selection trades one against the other\cite{kirkwood1977evolution,kirkwood1979evolution,abrams1995optimality,kozlowski1996optimal,cichon1997evolution,baudisch2008inevitable}.

Yet, birth patterns follow no regularity as elegant as the Gompertz law of mortality. Instead, birth rates rise, peak and then decline with age in humans, in most mammals\cite{lemaitre2020female,lemaitre2017reproductive} and in many other species\cite{coale1974model,jones2014diversity}. Given how closely survival and reproduction depend on each other, should not a strong regularity in one leave its mark on the other? Such a mark may have long been obscured by a mismatch in measurement, with births measured as rates per woman and deaths as risks among those still alive.

Indeed, hump-shaped fertility schedules resemble hump-shaped distributions of death counts with age and become formally equivalent once properly normalised\cite{hoem1971interpretation}. At the same time, studies of progression to the next birth, the diffusion of childbearing and the onset of sterility\cite{murphy1972gompertz,booth1984transforming,ross1981gompertz,goldstein2010behavioral,pittenger1973exponential} locate exponential signals in cumulative fertility measures. Thus, with comparable measures, a matching regularity between mortality and fertility might reveal itself. Comparable measurement, however, has been fundamentally hindered, because a hazard of fertility requires parity-specific analysis, which does not lend itself to analogous treatment with mortality.

A feasible way towards a shared analysis of birth and death opens by shifting perspective. Just as every person dies once, every child is born once. Instead of considering women, who may give birth several times or not at all, the Born Once, Die Once (B1D1) framework\cite{baudisch2021born,baudisch2026fertility} therefore considers a child's risk of being born to a mother of a certain age. At each maternal age, it defines this risk among the children not yet born to a cohort of mothers with completed fertility (Methods). The framework requires no more than a life table and applies to humans and other species alike. 

% -------------------------------------------------
\section*{Results}
% -------------------------------------------------

In this section, we connect Hamilton's formalism with the B1D1 framework. We then ask whether birth follows a simple empirical law of age, as death does, and whether evolution has left the two processes with a shared pace.

% -------------------------------------------------
\subsubsection*{Each hazard sets the pace of selection on the other}
% -------------------------------------------------

Within the B1D1 framework, Hamilton's reciprocity becomes fully evident. In a population that neither grows nor shrinks, Hamilton's force of selection on survival is proportional to the births still to come. And these form the B1D1 survival function (equation~\eqref{eq:b1d1-survival}; Methods). We show that the birth hazard measures how fast selection on survival weakens with age, just as the death hazard measures the weakening force of selection on reproduction\cite{hamilton1966moulding,baudisch2026fertility}.

Each process sets the pace at which selection on the other diminishes, like mutual pace-makers. For populations that grow or shrink, the link takes a more general form, in which the ratio of the death hazard to the birth hazard measures how strongly selection acts on survival relative to reproduction at each age, when mutations affect vital rates proportionally (Methods). 

This reciprocal moulding over age motivates a new hypothesis: in general, regular death patterns should imply regular birth patterns, and their paces of change should align. The Gompertz law of mortality should thus imply that the risk of being born rises exponentially with age at a pace similar to the risk of dying.

The data could reject this hypothesis of a shared exponential law in several ways. First, the log birth hazard could bend over the ages that hold most births, which would disprove an exponential rise. Second, synthetic hump-shaped schedules could reproduce the observed pattern, exposing it as an artefact of the measure. Third, the data could also weaken the evolutionary argument if birth and death rise exponentially but at different paces, because these should align through the proposed age-specific mechanism. Fourth, the exponential rise could be confined to particular birth orders, such as first births. Because the proposed evolutionary mechanism holds for all births alike, such a confined rise would point to social mechanisms instead.

We test our hypothesis with 970 completed cohort fertility schedules from 31 populations in the Human Fertility Database, for women born between 1879 and 1969 and observed over the whole reproductive span (ages 12--55). For 13 of these populations, we matched 241 cohorts born between 1879 and 1939 with female cohort mortality from the Human Mortality Database\cite{hfd_database,hmd_database}, keeping only cohorts observed from ages 30 to 85 (Extended Data Table~\ref{tab:ed-data}). We fit each cohort separately and summarise the results by medians across all cohorts of all populations. These summaries describe a metapopulation rather than any single population (Methods).

The B1D1 approach allows measuring the birth and death hazards in the same way, as the events at each age divided by those still at risk (Extended Data Fig.~\ref{fig:ed-b1d1}; Methods). For births, those at risk are the children left to be born; for deaths, they are the women still alive. We compare the two hazards on the log scale, where an exponential rise would form a straight line. We follow their age-specific slopes, the change from one age to the next, and fit Gompertz models, whose slope $\beta$ is the annual proportional rise of the hazard.

% -------------------------------------------------
\subsubsection*{Births and deaths share a common pace}
% -------------------------------------------------

\begin{figure}[htb!]
    \centering
    \includegraphics[width=\textwidth]{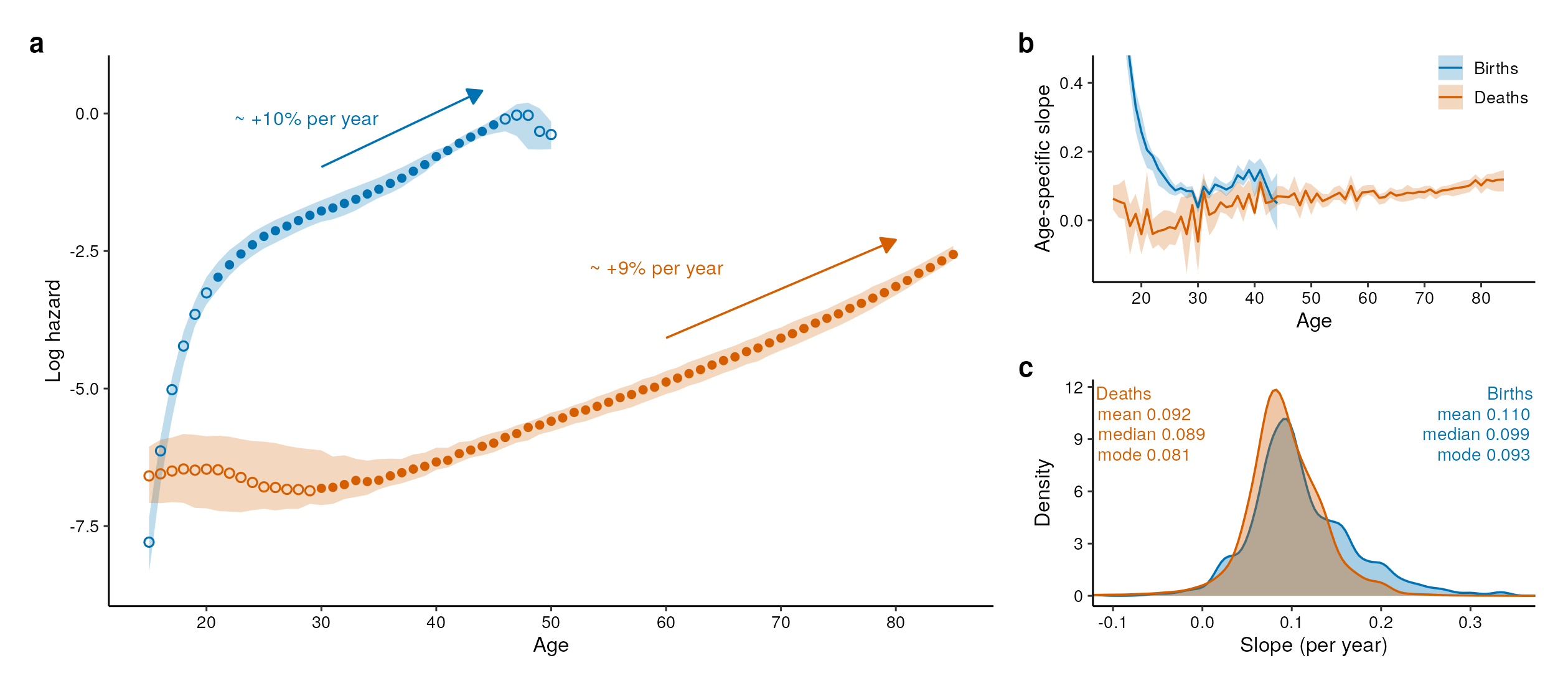}
    \caption{\textbf{Birth and death hazards rise exponentially with age at a similar pace.}
    \textbf{a}, Median log birth hazard (blue) and median log death hazard (orange) across the 241 matched cohorts; observed values, no model fitted; bands, interquartile ranges. Filled points mark the ages used in \textbf{c}; arrows show the median age-specific slope. \textbf{b}, Age-specific slope of the log hazard (its change from one age to the next) for births and deaths in the same cohorts; lines, medians; bands, interquartile ranges. \textbf{c}, Distribution of age-specific slopes in the matched cohorts, from onset to age 45 for births and from age 30 to 85 for deaths. 
    }
    \label{fig:hazards}
\end{figure}

Figure~\ref{fig:hazards}a reveals that birth and death hazards rise almost in parallel over adult ages. The median log birth hazard rises steeply as women enter childbearing and then almost linearly from about age 20 until births become sparse. By contrast, the median log death hazard stays low after child mortality until about age 30, while accidents, infections and other causes unrelated to senescence still weigh heavily on it. After age 30, like the birth hazard, it rises almost linearly. As expected, the two measures lie at different levels and cover different ages. Their pace, however, is much the same.

The age-specific slopes make this comparison explicit (Fig.~\ref{fig:hazards}b; the arrows in Fig.~\ref{fig:hazards}a mark their medians). The slope of the birth hazard falls sharply during the entry into childbearing and fluctuates around 0.1 afterwards. The slope of the death hazard stays low until about age 30 and then climbs gradually towards 0.1, so that between ages 30 and 45 it remains below the slope of the birth hazard. This gap results from deaths unrelated to senescence. Because they change little with age, they tend to flatten the rise of the death hazard, as already visible from Fig.~\ref{fig:hazards}a before age 30. Across their respective age ranges, the two slopes nonetheless have largely overlapping distributions (Fig.~\ref{fig:hazards}c), with medians of 0.099 for births and 0.089 for deaths.

To see the rise associated with senescent deaths, we fitted Gompertz models to both hazards (Extended Data Fig.~\ref{fig:ed-mort}), with a Makeham component for mortality that accounts for deaths unrelated to senescence. With these removed, the median Gompertz slopes are 0.101 for births and 0.104 for deaths, with similar means and modes, and differ by 0.003. A test of equivalence, which asks whether the difference is small enough to ignore rather than whether it is zero, places it within a margin of $\pm$0.01 per year ($P=0.024$; Methods). Hence, birth and death hazards rise at an equivalent pace, close to the previously reported individual rate of female ageing of 0.107\cite{patricio2026rhythm}.
% -------------------------------------------------
\subsubsection*{The birth hazard rises exponentially}
% -------------------------------------------------

\begin{figure}[htb!]
    \centering
    \includegraphics[width=\textwidth]{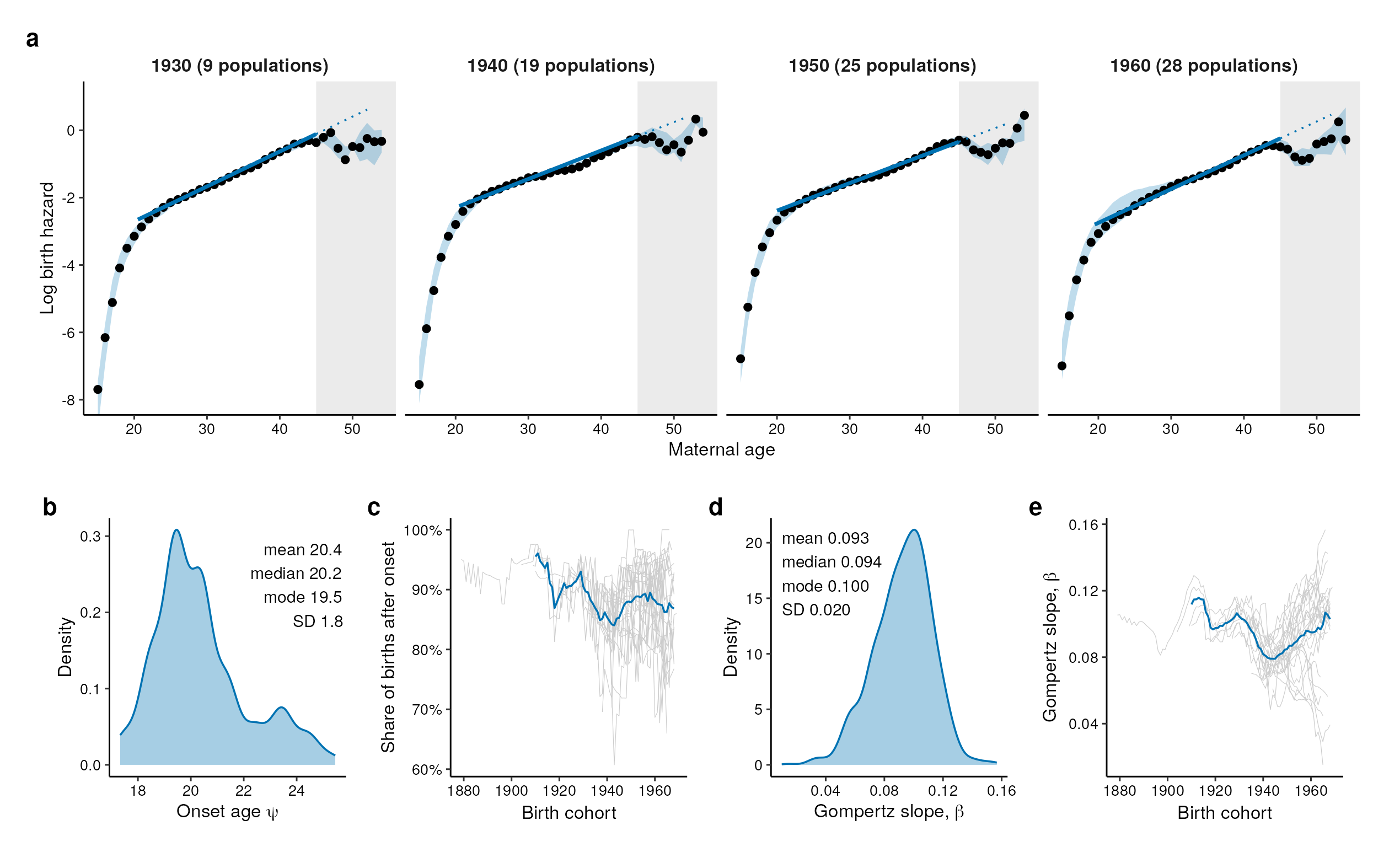}
    \caption{\textbf{The birth hazard rises exponentially from about age 20.}
    \textbf{a}, Median log birth hazard (points) and interquartile range across populations (band) for four cohorts. Line, Gompertz fit with the median level and slope, drawn from the median onset and dotted beyond age 45; grey shading marks ages above 45, where few births occur. \textbf{b}, Distribution of the Gompertz onset age $\psi$. \textbf{c}, Share of births after Gompertz onset, by birth cohort; grey lines, populations; blue line, mean across populations, for cohorts observed in at least four populations. \textbf{d}, Distribution of the Gompertz slope $\beta$. \textbf{e}, $\beta$ by birth cohort, as in \textbf{c}. 
    }
    \label{fig:gompertz}
\end{figure}

A shared slope does not mean a shared regular pattern. This only holds if birth also follows an exponential law, as death does. Therefore, we tested the form of the birth hazard in all 970 fertility schedules. Figure~\ref{fig:gompertz}a shows that, for the 1930, 1940, 1950 and 1960 cohorts, the median log hazard rises steeply at the youngest ages and becomes close to linear between ages 20 and 45. Beyond age 45, at ages that hold at most 0.5\% of a cohort's births, the hazard becomes erratic. The exponential phase begins at an onset age, $\psi$, of about 20 years (Fig.~\ref{fig:gompertz}b) and contains almost $90\%$ of the births (Fig.~\ref{fig:gompertz}c). In other words, for almost nine in ten children, the risk of being born rises exponentially with the age of their mother.

The Gompertz model fits this phase closely. At each age from 21 to 43, the median observed hazard lies within 6\% of the fitted one, and letting the line bend, with a quadratic or a spline, changes the fitted hazard by only about 4\% to 6\% over the ages that hold 95\% of births after onset (Extended Data Fig.~\ref{fig:ed-fit}; Supplementary Note).

A close fit, however, does not show that the rise belongs to the birth process itself rather than to the measure. Every schedule ends at the last age of childbearing, so its B1D1 hazard rises as its children left to be born run out, whatever its shape. To test whether the end of the schedule alone explains the observed rise, we built synthetic hump-shaped schedules from four distributions (truncated normal, gamma, beta and skew-normal), each matching an observed cohort in the timing and spread of its births (Extended Data Fig.~\ref{fig:ed-nulls}).

The synthetic hazards also rise, but they bend more than the observed ones, and in 78\% to 93\% of cohorts the observed hazard is straighter than the synthetic ones built from it (Supplementary Note). Strikingly, none of the four families matches the death hazards under the equivalence test, whereas the observed birth hazards do (Methods). The end of the schedule thus explains why the birth hazard rises, but not why it rises exponentially.

% -------------------------------------------------
\subsubsection*{The slope follows tempo, not quantum}
% -------------------------------------------------

\begin{figure}[htb!]
    \centering
    \includegraphics[width=\textwidth]{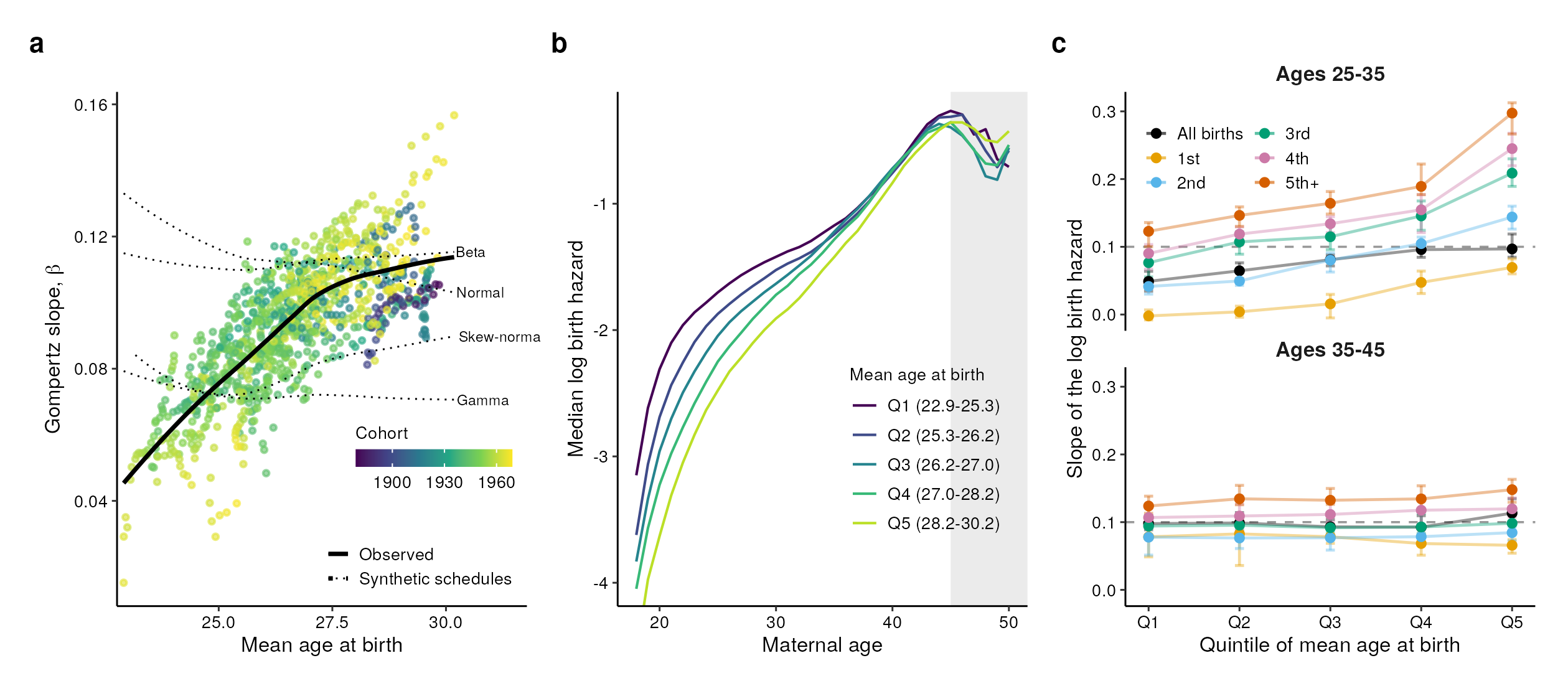}
    \caption{\textbf{The slope of the birth hazard rises with the mean age at birth.}
    \textbf{a}, $\beta$ against mean age at birth for each schedule, coloured by birth cohort. Solid line, local regression; dotted lines, the same for each family of synthetic schedules (Extended Data Fig.~\ref{fig:ed-nulls}). \textbf{b}, Median log birth hazard by quintile of mean age at birth; shading marks ages above 45. \textbf{c}, Slope of the log birth hazard over ages 25--35 and 35--45, median by quintile of mean age at birth, for all births (black) and each birth order (colours; quintiles of the mean age at birth of that order); bars, interquartile ranges; dashed line, 0.1.}
    \label{fig:timing}
\end{figure}

The Gompertz slope, $\beta$, centres near 0.1 (Fig.~\ref{fig:gompertz}d), and across birth cohorts its mean stays between about 0.08 and 0.12 (Fig.~\ref{fig:gompertz}e). Figure~\ref{fig:timing} reveals that most of the variation in $\beta$ follows the tempo of fertility, that is, the timing of births, rather than its quantum, the number of births per woman. The Gompertz slope rises from about 0.05 to 0.10 as the mean age at birth goes from 23 to 27 years, and then levels off near 0.11 (Fig.~\ref{fig:timing}a). By contrast, the synthetic schedules, which share the timing of the observed ones, do not reproduce this rise. 

Figure~\ref{fig:timing}b, which groups the schedules into quintiles of the mean age at birth, shows that the relationship between $\beta$ and the mean age at birth arises at young ages. Quintiles with a later mean age at birth have lower hazards at young ages, but the hazards converge with age, so a hazard that starts lower must rise faster. By age 35 most of the gap has closed, and by age 40 the five quintiles lie at about the same level and rise together.

Between ages 25 and 35, the slope of the log hazard ranges from 0.05 in the quintile with the youngest mean age at birth (Q1) to 0.10 in the oldest (Q5), whereas between ages 35 and 45 it lies between 0.09 and 0.11 in every quintile (all births, Fig.~\ref{fig:timing}c). In Q1 the slope roughly doubles from ages 25--35 to ages 35--45, so the log hazard bends upwards. The exponential form therefore holds most closely in the quintiles where births come later. 

By contrast, the slope barely changes with the quantum, measured by completed cohort fertility. Across schedules, $\beta$ is nearly unrelated to it (Pearson correlation 0.03, $P=0.34$, $n=970$), and the hazards of cohorts with 1.5 to 3.4 children per woman lie close together from about age 25 and almost coincide after 35 (Extended Data Fig.~\ref{fig:ed-ccf}). The slope thus varies with when women have their children, not with how many they have.

% -------------------------------------------------
\subsubsection*{The rise persists across birth orders}
% -------------------------------------------------

\begin{figure}[htb!]
    \centering
    \includegraphics[width=\textwidth]{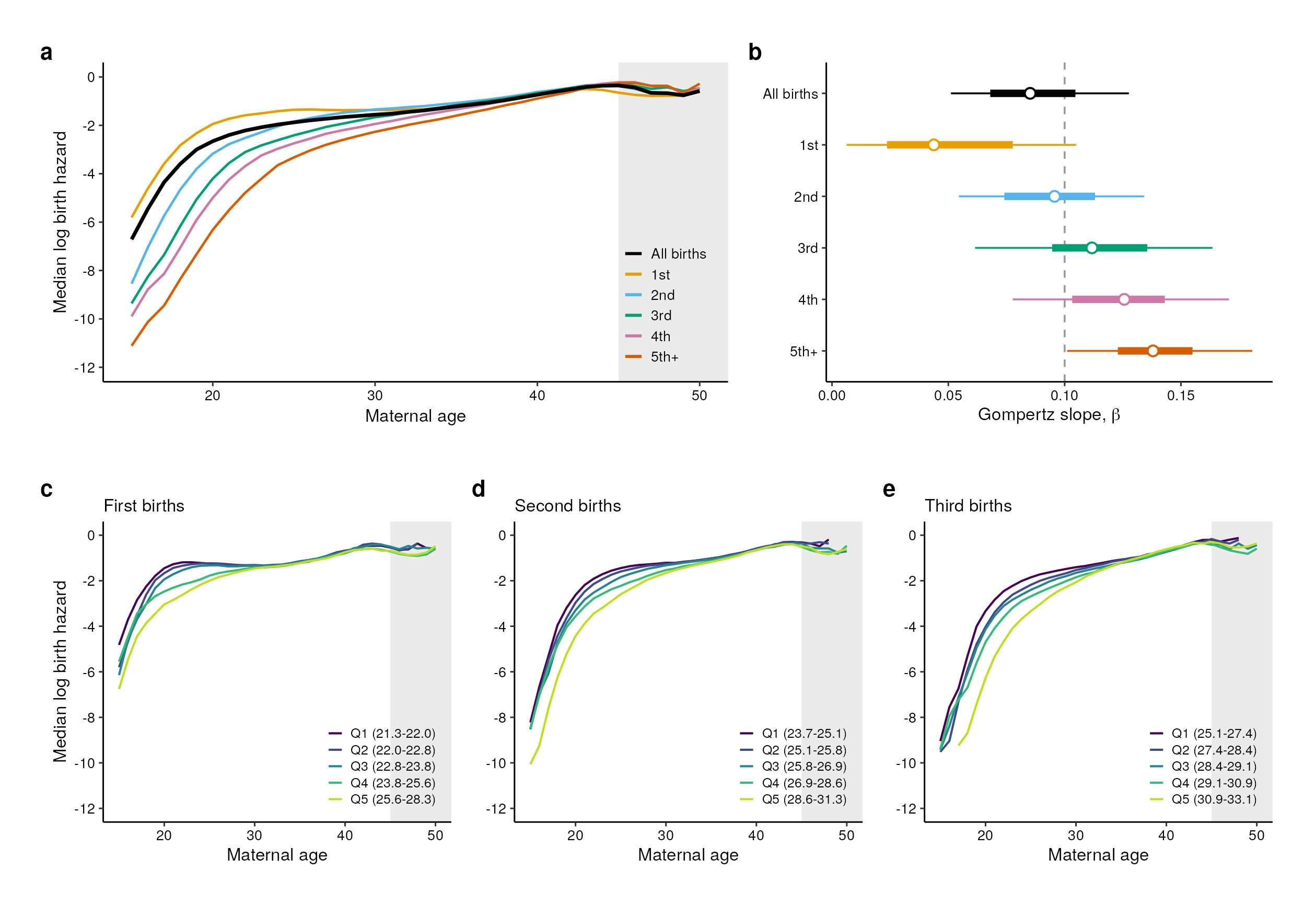}
    \caption{\textbf{The rise of the birth hazard persists across birth orders.}
    All panels show the 361 cohorts from 19 populations with births recorded by order; all births (black) refer to the same cohorts. \textbf{a}, Median log birth hazard by birth order. \textbf{b}, Gompertz slope $\beta$ by birth order; points, medians; thick bars, interquartile ranges; thin bars, 5--95\% ranges; dashed line, 0.1. \textbf{c}--\textbf{e}, Median log birth hazard by quintile of the mean age at birth of that order, for first (\textbf{c}), second (\textbf{d}) and third (\textbf{e}) births. Shading marks ages above 45.}
    \label{fig:order}
\end{figure}

The convergence after 35 holds for all births together, which may hide the effects of birth order and of entry into parenthood. First births make up almost two in five of all births in these cohorts. They are mainly socially determined\cite{mills2011people} and cluster at young ages. Do first births drive the convergence? To find out, we repeated the analysis for each birth order in the 361 cohorts, from 19 populations, for which births are recorded by order (Fig.~\ref{fig:order}; Extended Data Fig.~\ref{fig:ed-order} and Table~\ref{tab:ed-data}; Methods).

The Gompertz slope rises with birth order (Fig.~\ref{fig:order}a,b), from 0.044 for first births, whose hazard is nearly flat from about ages 22 to 32, to 0.138 for fifth and higher births. The hazards of second and third births, which make up almost half of all births in these cohorts, rise with slopes of 0.096 and 0.112, against 0.085 for all births in the same cohorts.

Within every birth order, the hazards of early and late childbearers converge with age, as they do for all births (Fig.~\ref{fig:timing}b). Figure~\ref{fig:order}c--e shows this for the first three orders, and Extended Data Fig.~\ref{fig:ed-order}c for all five. Before age 35 the slope of every order rises with the mean age at birth. Notably, after 35 it no longer depends on timing within any order and instead climbs with each further child, from about 0.07 for the first to 0.11 for the fourth and 0.12--0.15 for the fifth and higher (Fig.~\ref{fig:timing}c). Because early and late childbearers converge within second and later births as well, the convergence seen for all births does not come from first births.

% -------------------------------------------------
\subsubsection*{A first look beyond humans}
% -------------------------------------------------

\begin{figure}[htb!]
    \centering
    \includegraphics[width=\linewidth]{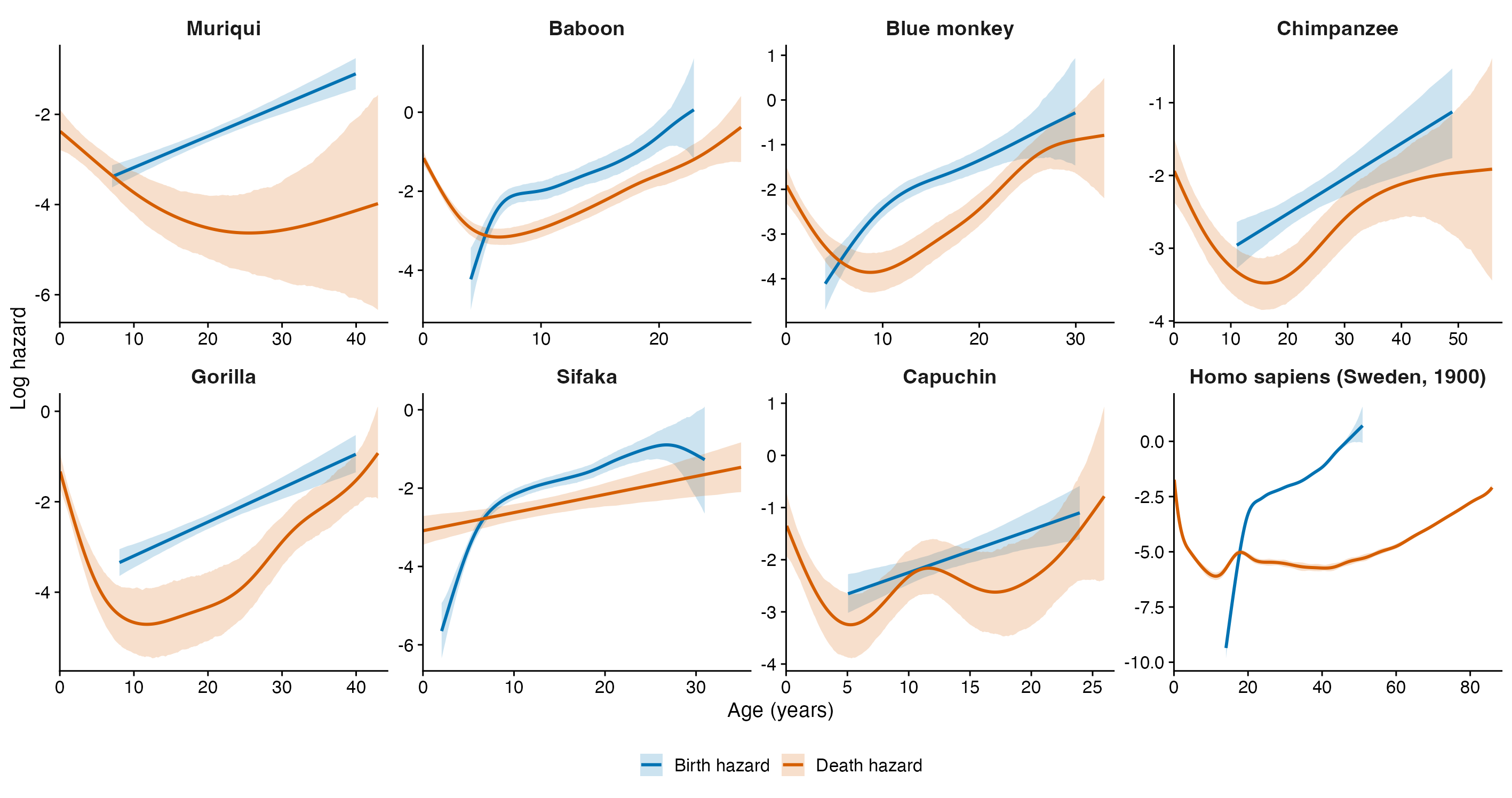}
    \caption{\textbf{Birth and death hazards of seven wild primates and humans.}
    Log birth hazard (blue) and log death hazard (orange) by age, females. Primates\cite{bronikowski2016female}, life tables pooled over all study years; humans, women born in Sweden in 1900. Lines, P-spline smooths; bands, pointwise 95\% intervals.}
    \label{fig:species}
\end{figure}

Humans are the only species for which completed cohorts record births and deaths in such detail. For other species, life tables offer a first look. Figure~\ref{fig:species} shows the birth and death hazards of seven wild primate populations, each followed at the level of individuals for at least 29 years\cite{bronikowski2016female}, next to one human cohort, Swedish women born in 1900. Each primate life table pools all females and years of a study, so it describes how survival and reproduction change with age on average over decades, not the lives of females born in a given year (Methods).

In every species, the birth hazard rises with age across the reproductive span. In muriquis, chimpanzees, gorillas and capuchins it rises almost linearly on the log scale, whereas in baboons, blue monkeys and sifakas it climbs steeply at first and more slowly afterwards. The death hazards are less uniform. In most species they fall after infancy and rise again later, and their bands widen at old ages, where few females remain. Because of this averaging, and because the births in these tables depend on survival as well as on fertility (Methods), we read the figure for the shape of the hazards and do not compare their slopes.

% ============================================================
% Discussion
% ============================================================
% -------------------------------------------------
\section*{Discussion}
% -------------------------------------------------

This study supports the hypothesis that the Gompertz law of mortality also holds for human fertility. In the 241 cohorts matched for birth and death, the slopes of the two hazards are equivalent. Across 970 completed cohorts, the risk of being born rises exponentially from about age 20, over the ages that hold almost nine in ten births. The slope of the birth hazard differs between earlier and later mean ages at birth (tempo), yet the hazards converge after age 35 and, for all births together, rise at a shared pace of around 0.1. By contrast, the total number of births (quantum) barely affects the slope. The convergence of early and late childbearers holds for every birth order.

The shared regularity of birth and death becomes visible not in their age distributions but in their representation as hazards. This exponential pattern is unlikely to be an artefact of the B1D1 measure. Hazards necessarily rise as they approach the upper limit of a distribution, yet moment-matched synthetic schedules reproduce neither the patterns found in the data nor their relationship with mortality.

% -------------------------------------------------
\subsubsection*{Evidence across species}
% -------------------------------------------------
The regularity we report comes from industrialised populations with low mortality and low fertility, in which contraception and deliberate stopping shaped fertility. Though these largely WEIRD (Western, Educated, Industrialised, Rich and Democratic) populations are far from representative of the full range of conditions experienced by \emph{Homo sapiens}, their historical, cultural and economic variation suffices to reveal a regular signal. Whether this signal persists in low- and middle-income countries, and in historical and natural-fertility populations such as the Hutterites and pre-industrial Quebec\cite{larsen1993hutterite,eijkemans2014too,invernizzi2026individual}, remains to be corroborated.

Because our argument is evolutionary at its core, more conclusive answers need to come from data on non-human species. Figure~\ref{fig:species} offers a first glimpse at seven wild primates. Their birth hazards, too, rise with age, in line with the reproductive senescence documented in some of these populations\cite{alberts2013reproductive}. Part of this rise, however, follows from survival, because a female who dies takes the births still to come with her. Yet, life tables pooled over decades from single study populations are too sparse to separate the two, or  to tell whether birth and death share a pace.

Such tests need data that follow survival and reproduction long enough, and in large enough numbers, to resolve both hazards. From primates\cite{colchero2021long} and mammals\cite{promislow1991senescence} to diverse species that exhibit Gompertz mortality alongside hump-shaped fertility schedules\cite{jones2014diversity,finch1994longevity}, longitudinal data from captive and wild populations offer an opportunity to test our hypothesis in comparative studies of ageing\cite{lemaitre2024biodemography,burger2024human}.

Our argument is not confined to the Gompertz law, as it rests on Hamilton's formalism, which holds for any pattern of mortality and fertility\cite{hamilton1966moulding}. It further implies separate predictions for pattern and pace. A marked regular pattern in one process should imply a marked regular pattern in the other, because the two processes inseparably co-evolve, but regular need not mean the same mathematical function. A shared pace should follow because each process sets how strongly selection acts on the other at every age\cite{hamilton1966moulding}. This reasoning is no theoretical proof, but it argues for including the full diversity of ageing patterns\cite{jones2014diversity} when testing for shared regularities and shared slopes of birth and death.

% -------------------------------------------------
\subsubsection*{Study design limitations}
% -------------------------------------------------
The reported results reflect metapopulation patterns pooled across cohorts. They reflect neither the experience of a specific population nor that of an individual. Yet, the metapopulation slope of 0.104 for mortality lies close to the individual rate of female ageing of about 0.107, reported earlier for eight of the populations we investigated\cite{patricio2026rhythm}. This individual-level value derives from a frailty model that removes period shocks and long-term trends, and it remains stable across cohorts. Frailty selection, which removes the frailest women first, partly explains the remaining gap\cite{vaupel1979impact}. Whether heterogeneity in women's fecundability\cite{larsen1993hutterite} similarly slows the population birth hazard remains unknown. Still, the closeness of the metapopulation slope and the individual rate of ageing is consistent with the little variation in the pace of ageing found within primate species\cite{colchero2021long}.

Shifting the perspective from the mother to the child with the B1D1 method was essential to reveal a shared law of birth and death. The method does not account for childless women or for children never born because their mothers died. However, for an evolutionary argument this restriction may not be too critical, because natural selection acts on traits passed on by individuals who survive and reproduce.

% -------------------------------------------------
\subsubsection*{A new empirical benchmark}
% -------------------------------------------------

The shared Gompertz law provides a strong new benchmark for demographic modelling, especially by aiding coherent forecasting of birth and death. For society, better forecasts could improve critical information, e.g., on labour supply, pension costs and health-care spending in the face of population ageing. In other species, this information may help to manage population crises, such as extinctions or explosions, which challenge demographic resilience worldwide\cite{CAPDEVILA2020776}. Whether in human or non-human populations, a hazard for births opens the door to applying the rich toolbox of mortality modelling to fertility, such as frailty models, life-table measures or Lee--Carter-type stochastic forecasting models, supporting the methodological foundation of the population sciences.

With a Gompertz law for fertility, a theory of ageing needs to explain not just one but two regularities. Our theoretical argument for a shared regularity builds on Hamilton's formalism. By itself, however, this formalism does not mathematically imply our findings. They concern the outcome of evolution, and predicting that outcome requires both the forces of selection\cite{hamilton1966moulding} and the trade-offs among vital rates, that is, how changes at one age necessitate related changes at other ages within and between survival and reproduction\cite{WENSINK2014176}. Our analysis neither assumes nor informs about trade-offs between mortality and fertility. How changes in the number and timing of births, or in the ages at menarche and menopause, should affect survival and longevity in individual life histories therefore remains a related but separate question.

Finding shared exponential patterns with shared slopes is thus an empirical result, rooted in Hamilton's formalism, yet not implied by any of the evolutionary theories of ageing without further assumptions. The observed regularities thereby set a new quantitative benchmark, which evolutionary theories need to meet through formal modelling: they need to explain why the forces of selection on survival and on reproduction would keep the fixed balance that a shared slope entails over the ages at which both hazards rise exponentially (Methods). 

For such modelling, the B1D1 method reveals a direct mathematical relationship between Hamilton's forces of selection and the birth and death hazards, which holds for growing and shrinking populations alike, and thereby supports evolutionary analysis.

% -------------------------------------------------
\subsubsection*{A signal of systemic ageing}
% -------------------------------------------------

How can we be sure, however, that we measure a true signal of ageing and not just the consequences of social behaviour? Individual choices shape the timing, level and width of the typically hump-shaped fertility schedules, for example through education, couple formation, and contraception in modern societies\cite{mills2011people,kohler2002emergence}. In principle, social diffusion and deliberate stopping alone could produce an exponentially rising birth hazard (Methods, \emph{Contagion and depletion}). Yet, theory struggles to explain the observed fertility patterns from the entangled processes of complex behaviour\cite{huinink2015explaining}. And nothing evident in these processes suggests a cause that would tie the slope of the birth hazard to that of female mortality. Such a connection more likely emerges from shared physiological processes of systemic ageing.

This argument is further strengthened by the hazards of early and late childbearers, which converge after age 35 for all births (Fig.~\ref{fig:timing}b,c) and within every birth order (Fig.~\ref{fig:order}c--e), at the ages when ageing most strongly impairs reproduction. Fecundability, for example, declines as the loss of ovarian follicles accelerates\cite{faddy1992accelerated}, the rate at which women become sterile rises exponentially with age\cite{pittenger1973exponential}, and the follicular atresia rate increases exponentially with age, with an exponent of about 0.1 per year (G.~Pridham and U.~Alon, personal communication).
%manuscript in preparation). 
In pre-industrial Quebec, a natural-fertility population, the annual birth probability of individual women begins to decline at a mean age of about 32.5 years\cite{invernizzi2026individual}, just before the age at which the hazards of early and late childbearers converge in our analysis. Last but not least, the ovaries have been suggested as systemic regulators of broader physiological health and ageing\cite{garrison2026beyond}.

Systemic ageing summarises how interconnected biological processes that unfold with age collectively produce the ageing phenotype, associated with loss of physiological integrity, impaired function and increased vulnerability to disease. Integrative hallmarks of ageing may ultimately set the pace of organismal ageing\cite{lopez2023hallmarks}. More generally, the pace of ageing may result from accumulating stochastic variation, which suffices to predict chronological and biological age and can support the building of ageing clocks\cite{meyer2024aging}. Ageing clocks based on DNA methylation now offer a universal, highly accurate biomarker of biological ageing across tissues and even across mammalian species\cite{lu2023universal}.

As the ultimate consequence of these predictable and conserved ageing processes, birth and death hazards, we argue, rise exponentially with age at a shared pace. Between ages 20 and 45, when the ageing phenotype typically does not yet cause death, it still impairs fecundability and successful childbearing, as the exponentially rising birth hazard shows. Between ages 30 and 85, ageing-related mortality gains importance, and once the age-independent component is taken out, the death hazard continues the pattern of the birth hazard with a similar and steady slope (0.101 versus 0.104; Extended Data Fig.~\ref{fig:ed-mort}).

Although these medians pooled across populations differ conceptually from both population and individual rates of ageing, they still align well with the individual rate of female ageing reported above. Our metapopulation slopes appear to preserve the signal. The median was chosen to smooth out distortions due to specific cultural, historical or economic conditions and to carve out the evolutionary pattern. We thus propose that systemic ageing leaves its mark in the form of regular birth and death hazards with shared slopes typical of a species. This characteristic pace of systemic ageing is observed at the metapopulation level and represented by a summary measure, here the median, across populations living in various environmental conditions. For humans, this pace of systemic ageing may be close to 0.1.

% -------------------------------------------------
\subsubsection*{Shared determinants as targets for health intervention}
% -------------------------------------------------

With a shared Gompertz law of birth and death, ageing research gains a second regularity, and a theory of ageing must explain both. An answer requires integrating the hallmarks of ageing\cite{lopez2023hallmarks}. We envision that such integration could be supported by framing the primary, antagonistic and integrative hallmarks of ageing as a balance of birth and death processes, quantified by hazards as demonstrated in this study. For example, the birth and death hazards of units of damage could quantify the occurrence and removal of damage. Likewise, the birth and death of cells capture the regeneration of tissue, just as the birth and death of cell components can quantify cell maintenance. Whether such birth and death patterns follow shared regularities, and how or if their paces contribute to the pace of the whole organism, remain open questions. 

Yet, a shared lens may help to connect empirical results coherently and to integrate the hallmarks of ageing concerning damage accumulation, gene regulation, or communication pathways into a deeper understanding of systemic ageing across species and scales. Our finding of a shared pattern and pace of ageing points to shared determinants of birth and death patterns. Shared determinants, once uncovered, may serve as promising targets for health interventions with the strongest leverage to improve overall human health.

% ============================================================
% MAIN REFERENCES
% ============================================================
\bibliographystyle{unsrtnat}
\footnotesize \bibliography{references}

% ============================================================
% METHODS
% ============================================================

\section*{Methods}

% -------------------------------------------------------------
\subsection*{Data}
% -------------------------------------------------------------
\paragraph*{Human fertility.} We used cohort births by single year of maternal age from the Human Fertility Database (HFD)\cite{hfd_database}, counted by calendar year and age reached during the year so that each count belongs to one birth cohort at one age. We kept cohorts observed at every age from 12 to 55. For the United Kingdom and Germany we used the constituent populations rather than the national series, so that no birth is counted twice.

In total, 970 cohorts from 31 populations met these conditions, covering women born between 1879 and 1969 and 456 million births (Extended Data Table~\ref{tab:ed-data}). For the same cohorts, we took completed cohort fertility from the HFD.

\paragraph*{Human birth order.} For the analysis by birth order, we used HFD cohort births by single year of age and birth order (first, second, third, fourth, and fifth and higher), keeping cohorts observed at every age from 12 to 55 for every order. In total, 361 cohorts from 19 populations, born between 1921 and 1969, met this condition (Extended Data Table~\ref{tab:ed-data}).

\paragraph*{Human mortality.} We used female cohort deaths and exposures by single year of age from the Human Mortality Database (HMD)\cite{hmd_database} and fitted ages 30 to 85, keeping only cohorts covering these ages. We excluded Central and Eastern Europe and the former Soviet Union, where exposure estimates are less reliable, and populations with fewer than about 2.5 million inhabitants, where death hazards are noisy.

We matched fertility and mortality by population and birth cohort. This gives 241 cohorts from 13 populations, born between 1879 and 1939 (Extended Data Table~\ref{tab:ed-data}). An earlier study of the individual rate of ageing analysed eight of these populations\cite{patricio2026rhythm}.

\paragraph*{Death hazard.} The HMD reports death rates, the number of deaths at each age divided by the person-years lived at that age. If the hazard of dying is constant within each year of age, this occurrence--exposure rate is the maximum-likelihood estimate of the hazard\cite{preston2000demography}, the same assumption under which we convert the B1D1 birth probability into a hazard (equation~\eqref{eq:b1d1-discrete-hazard}). We therefore refer to these death rates as the death hazard throughout.

\paragraph*{Wild primates.} For the comparison across species (Fig.~\ref{fig:species}), we used the female life tables of seven wild primate populations, each monitored at the level of individuals for at least 29 years, namely sifaka, muriqui, capuchin, baboon, blue monkey, chimpanzee and gorilla\cite{bronikowski2016female}. By one-year age class, the tables give deaths and permanent disappearances, the females at risk after half of the censored animals are removed, survivorship $l(x)$, fertility $m(x)$ and the offspring born. Females enter the tables at birth or, if already present when a study began or immigrating later, at first sighting, with their ages estimated from physical traits. Each table pools all study years into a single age pattern per population\cite{bronikowski2016female}. It therefore shows how survival and reproduction change with age on average over the study period, not how females born in a given year fared, and good and bad years are averaged out.

% -------------------------------------------------------------
\subsection*{The B1D1 birth hazard}
% -------------------------------------------------------------

The Born Once, Die Once (B1D1) framework makes the child the unit of analysis\cite{baudisch2021born,baudisch2026fertility}. A woman may give birth several times or not at all, so all-parity fertility rates lack the risk set of a single-event hazard. Each child, however, is born once, at one maternal age. The eventual children of a completed cohort therefore form a retrospective population whose ages at birth have density, survival and hazard functions, as in event-history analysis, with maternal age $x$ as the time scale.

% -------------------------------------------------------------
\paragraph*{Continuous birth functions.}
% -------------------------------------------------------------

Extended Data Fig.~\ref{fig:ed-b1d1} shows each step of the construction below for women born in Sweden in 1950. Let $b(x)$ denote the number of births per unit of maternal age at age $x$. The reproductive span extends from the first age of childbearing, $x_0$, to the last, $\omega$. Following the notation of the extended B1D1 framework\cite{baudisch2026fertility}, the children left to be born at age $x$ and total births in the completed cohort are
\begin{equation}
B(x)=\int_{x}^{\omega} b(u)\,\mathrm{d}u ,
\qquad
B=B(x_0).
\label{eq:b1d1-Bx}
\end{equation}

Normalising by $B$ gives the density of maternal age at birth, $f(x)=b(x)/B$, and its survival function, the share of children left to be born at age $x$,
\begin{equation}
S(x)=\frac{B(x)}{B}.
\label{eq:b1d1-survival}
\end{equation}

Because $S'(x)=-f(x)$, the population birth hazard is
\begin{equation}
\bar{h}(x)
=\frac{f(x)}{S(x)}
=\frac{b(x)}{B(x)}
=-\frac{\mathrm{d}}{\mathrm{d}x}\log S(x).
\label{eq:b1d1-hazard}
\end{equation}

From the child's perspective, equation~\eqref{eq:b1d1-hazard} is the risk of being born at maternal age $x$ among the children left to be born. From the mother's perspective, it describes how quickly the cohort realises the children left to be born. It is a retrospective, aggregate measure of the schedule, not an individual woman's hazard of conception or birth.

The offspring population contains births rather than women, so it excludes childless women. Siblings enter as separate observations, and we do not model dependence among births to the same woman. The population birth hazard can reflect biological capacity, partnership, contraception, postponement, parity composition, stopping behaviour and other differences among women, which these data cannot separate without further assumptions.

% -------------------------------------------------------------
\paragraph*{Discrete birth functions.}
% -------------------------------------------------------------

The data record births in single years of maternal age. Let $b_x$ be the number of births at age $x$ and $B_x=\sum_{i=x}^{\omega} b_i$ the children left to be born at the beginning of age $x$, so that total births are $B=B_{x_0}$ and the discrete survival function is $S_x=B_x/B$. In the B1D1 birth table, the one-year probability of being born at age $x$, conditional on remaining unborn at the beginning of that age, is $q_x=b_x/B_x$\cite{baudisch2021born}. If the continuous hazard is constant within the year, the corresponding rate is
\begin{equation}
\bar{h}_x=-\log(1-q_x).
\label{eq:b1d1-discrete-hazard}
\end{equation}
Equation~\eqref{eq:b1d1-discrete-hazard} links the continuous hazard in equation~\eqref{eq:b1d1-hazard} to the discrete likelihood used below. At the last age with births, $q_x=1$ by construction, because no children are left to be born after it. The hazard there is infinite, and we exclude that age from estimation. Any bounded schedule therefore produces a hazard that rises towards the end of reproduction, which is why we test the shape of the rise rather than the rise itself.

The reverse-cumulative risk set makes the hazard insensitive to left truncation but not to right truncation. Removing early births lowers total births but leaves $b(x)$ and $B(x)$ at later ages, and hence the hazard at those ages, unchanged. Treating a schedule that ends early as complete, by contrast, omits later births from the risk set, understates $B(x)$ and inflates the hazard. We therefore analysed only cohorts observed to the end of the reproductive span.

% -------------------------------------------------------------
\subsection*{A Gompertz model for the birth hazard}
% -------------------------------------------------------------

The Gompertz model assumes that the hazard changes by a constant proportion with each additional year of age. After the onset of the Gompertz phase (\emph{Segmented regression}), we write the birth hazard as
\begin{equation}
\bar{h}(x)=\alpha\exp(\beta x),
\qquad \alpha>0,
\label{eq:b1d1-gompertz}
\end{equation}
where $\alpha$ sets the hazard level and $\beta$ is the annual proportional increase of the post-onset hazard with maternal age. We refer to $\beta$ as the \emph{Gompertz slope of the birth hazard}. Note that the literature on mortality often calls $\beta$ the Gompertz rate, or the rate of ageing. We call it a slope, because it is the slope of the log hazard in age, and because the hazard itself is already a rate. On its own, $\beta$ does not determine the timing or duration of reproduction, which also depend on entry into childbearing and on the level $\alpha$.

% -------------------------------------------------------------
\subsection*{Contagion and depletion}
% -------------------------------------------------------------

Which processes could produce a Gompertz birth hazard? The hazard describes how fast the children left to be born are born with age, but not what drives this process. Here we show that it results from a balance between two terms in the changing birth density, one that builds on the births already occurring and one that uses up the children left to be born. This insight derives from standard relations between density, survival  and hazard function in survival and event-history analysis, which reflect the core of our method. It therefore applies to any event, deaths included.

Because $\bar{h}(x)=f(x)/S(x)$ and $S'(x)=-f(x)$, the relative derivative of the hazard is $f'(x)/f(x)+\bar{h}(x)$. Rearranged, this gives, for any schedule,
\begin{equation}
\frac{f'(x)}{f(x)}=\frac{\mathrm{d}}{\mathrm{d}x}\log\bar{h}(x)-\bar{h}(x).
\label{eq:si-density-growth}
\end{equation}
In other words, the density grows at the same rate at which the hazard rises, minus the hazard itself, which is true independently of any specific schedule. What sets a Gompertz hazard apart is the first term. If the hazard follows equation~\eqref{eq:b1d1-gompertz}, its logarithm rises by $\beta$, a constant slope at every age, and equation~\eqref{eq:si-density-growth} becomes
\begin{equation}
f'(x)=\underbrace{\beta f(x)}_{\text{contagion}}-\underbrace{\bar{h}(x)f(x)}_{\text{depletion}} .
\label{eq:b1d1-density-dynamics}
\end{equation}
The converse also holds. If $f'(x)=\beta f(x)-\bar{h}(x)f(x)$ at every age, equation~\eqref{eq:si-density-growth} gives $\mathrm{d}\log\bar{h}(x)/\mathrm{d}x=\beta$, and the hazard rises exponentially. Writing the depletion term with $\bar{h}(x)=f(x)/S(x)$, a Gompertz hazard and the dynamics of the density are therefore equivalent,
\[
\bar{h}(x)=\alpha e^{\beta x}
\quad\Longleftrightarrow\quad
f'(x)=\beta f(x)-\frac{f(x)^{2}}{S(x)} ,
\]
for some $\alpha>0$. For births, the equivalence applies over the ages after onset.

The two terms of equation~\eqref{eq:b1d1-density-dynamics} pull in opposite directions. The first, $\beta f(x)$, would make the birth density grow at the constant proportional rate $\beta$, so the more births occur at one age, the faster births increase. We call this term contagion in a formal sense, because it describes growth in proportion to the density's own level, whether or not births actually spread from one woman to another. The second term, $\bar{h}(x)f(x)=f(x)^2/S(x)$, slows this growth as the children left to be born are used up, and we call it depletion. Dividing equation~\eqref{eq:b1d1-density-dynamics} by $f(x)$ gives $f'(x)/f(x)=\beta-\bar{h}(x)$, so the density rises while the hazard lies below $\beta$ and peaks at the age where the hazard reaches $\beta$. Their balance thus turns an exponentially rising hazard into a hump-shaped density. Because depletion is present in every schedule, the equivalence also means that any process whose build-up runs at a constant proportional rate produces a Gompertz hazard, whatever drives it.

For births, both terms have social and biological interpretations. Childbearing responds to births among colleagues, friends and siblings\cite{pink2014fertility,buyukkececi2020family}, through social learning, social pressure and imitation\cite{bernardi2014social,kohler2001fertility,balbo2014does,lyngstad2010siblings}, within the limits of biological capacity\cite{leridon2004can}. Depletion arises as couples stop at their desired family size and as fecundability declines with age\cite{menken1986age,eijkemans2014too}. Social diffusion damped by deliberate stopping therefore has the structure of equation~\eqref{eq:b1d1-density-dynamics}, and it produces an exponentially rising birth hazard whenever births spread at a constant proportional rate. Goldstein's model of social diffusion damped by age, which yields a Gompertz curve for cumulative fertility\cite{goldstein2010behavioral}, gives one interpretation of contagion, and Pittenger's exponentially rising rate of sterility\cite{pittenger1973exponential} gives one of depletion, although neither has the form of equation~\eqref{eq:b1d1-density-dynamics}.

The balance between the two terms should shift with the timing of childbearing. Couples who stop young do so while fecundability is still high, whereas biological limits weigh more at later ages. As childbearing moves to later ages, biological depletion therefore gains weight. Postponement of first births since the 1970s has roughly doubled permanent involuntary childlessness in several European countries\cite{te2012effect,schmidt2012demographic}.

For deaths, the same equivalence holds with $f(x)$ the age distribution of deaths, $S(x)$ the proportion still alive and $\beta$ the Gompertz slope of mortality. The distribution of deaths peaks where the death hazard reaches $\beta$, the familiar condition for the modal age at death under the Gompertz law\cite{canudas2008modal}. Contagion then corresponds to damage that causes further damage. In reliability and network models of ageing, the failure of one component makes the failure of connected components more likely\cite{strehler1960general,gavrilov2001reliability,mitnitski2017aging,nielsen2024gompertz}, and senescent cells slow their own removal as they accumulate\cite{karin2019senescent}. Both mechanisms can produce an exponential rise in mortality. Depletion follows from the shrinking number of survivors.

In both processes, a Gompertz hazard balances a self-reinforcing build-up against the depletion of the events still to occur. The equivalence shows that social processes alone could produce the exponential rise of the birth hazard, but it cannot show which processes actually produce either term. Nor does either term tie the slope of the birth hazard to that of mortality. The parallel rise of birth and death hazards requires its own explanation.

% -------------------------------------------------------------
\subsection*{Statistical analysis}
% -------------------------------------------------------------

We analysed each fertility schedule separately. We fitted its birth hazard, located the onset of the Gompertz phase, and tested the form of the hazard after onset against flexible curves and against synthetic schedules with the same timing. We then fitted female mortality in the matched cohorts and compared the two hazards. Each cohort schedule counts as one observation (Extended Data Table~\ref{tab:ed-data}).

% -------------------------------------------------
\paragraph*{Likelihood and link function.}
% -------------------------------------------------
At the beginning of age $x$, $B_x$ births are still to occur. Each of these children is born either during age $x$ or later, so
\[
b_x \sim \mathrm{Binomial}(B_x,\ q_x),
\]
the likelihood of a discrete-time survival model in which each child contributes one trial per age until it is born\cite{prentice1978regression}. With the complementary log-log (cloglog) link and a hazard that is constant within each year of age, equation~\eqref{eq:b1d1-discrete-hazard} gives
\[
\mathrm{cloglog}(q_x)=\log\{-\log(1-q_x)\}=\log\bar{h}_x .
\]
A Gompertz hazard (equation~\eqref{eq:b1d1-gompertz}) is then linear in age, $\log\bar{h}_x=\log\alpha+\beta x$, and $\beta$ has the same meaning as the Gompertz slope of mortality, whatever the grouping of the data\cite{prentice1978regression}. The slope stays exactly $\beta$ even when the hazard rises within each year, because only the intercept changes.

Birth counts are overdispersed relative to the binomial, because siblings share a mother and women differ in fecundability, partnership and intentions. We therefore used quasi-likelihood with a binomial variance function\cite{wedderburn1974quasi} and scaled all standard errors by $\sqrt{\phi}$, with the dispersion $\phi$ estimated from the Pearson statistic of each fit. Each fit used every age from 12 to the last age at which $q_x<1$ and at least one birth occurred, a median of 40 ages (range 30--43). Dispersions were large (median 57, IQR 30--161), so binomial standard errors would have been too small by a factor of about eight.

% -------------------------------------------------
\paragraph*{Segmented regression.}
% -------------------------------------------------
The birth hazard has two phases (Extended Data Fig.~\ref{fig:ed-b1d1}c), a steep rise while women enter childbearing and a slower rise whose form we test. We fitted a continuous piecewise-linear model on the cloglog scale with one breakpoint $\psi$,
\[
\mathrm{cloglog}(q_x)=\gamma_0+\gamma_1 x+\delta\,(x-\psi)_+ ,
\qquad (x-\psi)_+=\max(x-\psi,0),
\]
so the log hazard has slope $\gamma_1$ before $\psi$ and $\beta=\gamma_1+\delta$ after it. We call $\psi$ the onset of the Gompertz phase, and $\beta$ is the Gompertz slope defined above. Because the model is continuous, the onset is the age at which one regime gives way to the other, not a jump in the hazard. We estimated $\psi$ jointly with the slopes using Muggeo's algorithm\cite{muggeo2003estimating} in the R package \texttt{segmented}\cite{muggeo2008segmented}, with 500 bootstrap restarts to avoid local optima, at least five ages on each side of $\psi$, and standard errors that include the dispersion.

% -------------------------------------------------
\paragraph*{Selecting zero or one breakpoint.}
% -------------------------------------------------
The breakpoint is undefined under a single straight line, so the usual likelihood-ratio test does not apply. We used Davies' test\cite{davies1987hypothesis}, which evaluates the dispersion-scaled signed square root of the drop in deviance at $k=20$ candidate breakpoints evenly spaced over the fitted ages. It then bounds the $P$ value of the largest of these statistics. We kept a breakpoint when $P<0.05$ and at least five ages lay on each side, and otherwise fitted one line to all ages. The test is two-sided. It rejected the single line in every schedule (largest $P=4.5\times10^{-33}$), and we kept a breakpoint in 963 of the 970 schedules; in the other seven we could not place it with five ages on each side.

We did not add further breakpoints. Because each schedule rests on a very large number of births, any additional breakpoint would be significant and would track small year-to-year irregularities. We tested smooth bending, the relevant alternative, directly against flexible curves (\emph{Linearity after onset}).

% -------------------------------------------------
\paragraph*{Summaries of each schedule.}
% -------------------------------------------------
For each schedule we recorded $\psi$, $\beta$ with its standard error, and the share of births after onset. Expected births are $\hat{b}_x=B_x\hat{q}_x$, and the share of births placed at the wrong age is $\tfrac{1}{2}\sum_x|\hat{b}_x-b_x|/\sum_x b_x$ over post-onset ages up to 45, halved because each misplaced birth counts once as a shortfall and once as an excess.

The age-specific slope $\Delta_x=\log\bar{h}_{x+1}-\log\bar{h}_x$ requires no model and equals $\beta$ at every age if the hazard is exactly exponential. We summarised distributions by medians and interquartile ranges. Modes are the peaks of kernel density estimates. Ages above 45 enter the fits, in which their small risk sets give them little influence, but every summary and comparison of births stops at 45. Births above age 45 make up a median of 0.04\% of a cohort's births, and at most 0.5\%.

Births are few at the edges of the reproductive span, and deaths in young adulthood and at the oldest ages. At these ages the log hazard is least precise, with a variance roughly the inverse of the number of events. When we pooled age-specific slopes across ages and cohorts (Fig.~\ref{fig:hazards}b,c) and when we summarised the gap between line and curve (\emph{Linearity after onset}), we therefore weighted each age by its births or deaths, so that sparse ages count less. Estimates from the likelihood, such as $\beta$ and $\psi$, need no such weights, because the likelihood already gives more influence to ages with more events.

% -------------------------------------------------
\paragraph*{Linearity after onset.}
% -------------------------------------------------
To test whether the post-onset log hazard is straight, we refitted the post-onset ages of each schedule with a quadratic in age and with a natural cubic spline with four degrees of freedom (three interior knots at quantiles of age), using the same likelihood, link and dispersion. The spline can capture undulations, such as a bump in the late twenties and a dip in the mid-thirties.

As with the breakpoints, $F$- and likelihood-ratio tests reject the line even where line and curve place births at almost the same ages, so we reported three effect sizes instead. They are the share of post-onset births at ages where line and curve differ by more than 10\% in the hazard, the median of their absolute difference over the ages holding the central 95\% of post-onset births, and their root-mean-square difference on the log scale (Extended Data Figs~\ref{fig:ed-fit}e,f and~\ref{fig:ed-nulls}c).

We also examined the residuals by age (Extended Data Fig.~\ref{fig:ed-fit}a), the births placed at the wrong age (Extended Data Fig.~\ref{fig:ed-fit}b,c) and a rescaling of all schedules to a common line. Aligning each schedule at its own onset and dividing the rise in log hazard since onset by its own $\beta$ puts every schedule on the 45-degree line if, and only if, each hazard is exponential after onset (Extended Data Fig.~\ref{fig:ed-fit}d).

% -------------------------------------------------
\paragraph*{Synthetic schedules.}
% -------------------------------------------------
To test the shape of the rise (\emph{Discrete birth functions}), we built synthetic schedules for each observed one. We used four families, a truncated normal, a gamma shifted to start at the first observed age, a beta rescaled to the observed age range and a skew-normal\cite{azzalini1985class}, each covering ages 12 to 55, as the observed schedules do. None implies an exponential hazard by construction.

We integrated each density over every year of age, truncated it to the observed ages and scaled it to the observed total births. We found its parameters by Nelder--Mead minimisation of the squared differences from the observed mean and standard deviation of age at birth (and skewness for the skew-normal), and kept a synthetic schedule only if these moments matched within 0.05. Moment matching succeeded for all 970 schedules in the truncated normal, gamma and beta families and for 945 in the skew-normal family. We used the synthetic schedules as expected counts and fitted them like the data.

We compared observed and synthetic schedules on five quantities: (i) $\beta$; (ii) the curvature of the post-onset log hazard; (iii) the change in the age-specific slope between ages 25 and 40; (iv) the relationship between $\beta$ and the mean age at birth; and (v) the slope of the log hazard over ages 25--35 and 35--45. For (ii), curvature is the root-mean-square difference between the line and the spline over post-onset ages up to 45 (ages weighted equally or by births; Extended Data Fig.~\ref{fig:ed-nulls}c). For (iii), the change in slope comes from a regression of $\Delta_x$ on age, expressed relative to the mean slope (zero for an exponential hazard, $-0.5$ if the slope halves), for schedules with onset at or before age 25. For (iv), we summarised the relationship by local regression.

For (v), we estimated the least-squares slope of $\log\bar{h}_x$ on age within each window, for schedules with a finite hazard at every age in it, and summarised it by its median within quintiles of the observed mean age at birth and by its correlation with the mean age at birth. We also compared curvature within pairs, each observed schedule against its own synthetic counterpart, with each age counting equally (Extended Data Fig.~\ref{fig:ed-nulls}).

% -------------------------------------------------
\paragraph*{Analysis by birth order.}
% -------------------------------------------------
For each birth order, the birth hazard is the births of that order at age $x$ divided by the children of that order left to be born. We analysed each of the 361 cohorts described in \emph{Data} order by order, with the same likelihood, Davies' test, segmented regression and synthetic schedules as above.

% -------------------------------------------------
\paragraph*{Relation to tempo and quantum.}
% -------------------------------------------------
We related the Gompertz slope of the birth hazard, $\beta$, to the tempo and the quantum of each schedule. We measured tempo by the mean age at birth, that is, the mean of the B1D1 density $f$ of each schedule. We measured quantum by completed cohort fertility, the average number of children born per woman by the end of the reproductive span, which in the HFD is the sum of the cohort's age-specific fertility rates\cite{jasilioniene2015methods}.

For each measure, we summarised its relation to $\beta$ across schedules by local regression and by the Pearson correlation, with a two-sided test of zero correlation, and we compared median log birth hazards across quintiles of the measure (Fig.~\ref{fig:timing}a,b; Extended Data Fig.~\ref{fig:ed-ccf}). We fitted the same local regressions to the synthetic schedules, which share the timing and spread of the observed ones, to show how much of each relation timing alone produces.

% -------------------------------------------------
\paragraph*{Fitting the death hazard.}
% -------------------------------------------------
For each matched female cohort we fitted a Gompertz--Makeham model\cite{gompertz1825,makeham1860law},
\[
\mu(x)=\kappa+\alpha\,e^{\beta x},\qquad \kappa\ge 0,
\]
where $\kappa$ is the age-independent Makeham component, $\alpha$ the level of the Gompertz component and $\beta$ the Gompertz slope. We modelled deaths as Poisson with mean equal to exposure times $\mu(x)$, estimated the parameters by maximum likelihood and took standard errors from the inverse Hessian, with the covariance scaled by the Pearson dispersion when it exceeded one. The Makeham component accounts for a median of 10\% of deaths over ages 30--85. We computed the age-specific slopes of the death hazard (Fig.~\ref{fig:hazards}) from the observed values, without fitting a model.

% -------------------------------------------------
\paragraph*{Comparing births and deaths.}
% -------------------------------------------------
Within the 241 matched cohorts, we show median log hazards by age (Fig.~\ref{fig:hazards}a) for ages observed in at least 20 cohorts. We pooled the age-specific slopes over cohorts and ages (births, from onset to 45; deaths, 30--85).

A test of difference can only fail to find a gap between the Gompertz slopes of the birth and death hazards; it cannot show that they are the same. We therefore used a test of equivalence\cite{schuirmann1987comparison}, which asks whether the difference between their medians is small enough to ignore. We set the margin at $\pm0.01$ per year, about a tenth of either slope.

The test turns the usual hypotheses around. Its null hypothesis is that the median Gompertz slopes of birth and death differ by at least the margin, $H_0\colon |\Delta| \ge 0.01$, where $\Delta$ is the difference between the two medians. The alternative is that they differ by less, $H_1\colon |\Delta| < 0.01$. A small $P$ value thus rejects a difference of 0.01 or more and supports equivalence. We called the slopes equivalent if the 90\% interval of $\Delta$ lay entirely within the margin, which corresponds to two one-sided tests at the 5\% level.

We obtained the interval from 2,000 bootstrap resamples. Each resample draws 13 populations with replacement and keeps all matched cohorts of every population drawn. We drew populations rather than single cohorts because neighbouring cohorts of one population are not independent, so the interval reflects variation between populations. The $P$ value is the larger of the shares of bootstrap differences at or beyond the two margins. The 90\% interval of the difference, $-0.008$ to 0.009, lies inside the margin ($P=0.024$), and the slopes would remain equivalent for any margin above 0.009.

The test compares the median Gompertz slopes of the two hazards, because the hypothesis concerns a pace shared by the two processes rather than the deviations of single cohorts. Matching ensures that both medians come from the same cohorts. As a stricter check, we applied the same test to the within-cohort difference between the two Gompertz slopes, which removes what the birth and death hazards of a cohort share. Its median is 0.000 (90\% interval $-0.009$ to 0.009; $P=0.039$), also within the margin.

To check whether the match follows from the timing and spread of births alone, we repeated the test with the Gompertz slopes of the synthetic schedules in place of those of the observed birth hazards, keeping the Gompertz slopes of the death hazard unchanged. None of the four families of synthetic schedules reaches equivalence ($P=0.179$, 1.000, 0.251 and 0.999 for the truncated normal, gamma, beta and skew-normal families).

% -------------------------------------------------
\paragraph*{Pooling across populations.}
% -------------------------------------------------
We report no population separately apart from Sweden's 1950 cohort, which illustrates the construction of the hazard and the synthetic schedules, and Sweden's 1900 cohort, which represents humans in the comparison across species (Fig.~\ref{fig:species}). Cohort trends are means across populations, shown only for cohorts observed in at least four populations.

% -------------------------------------------------
\paragraph*{Hazards across species.}
% -------------------------------------------------
% For the primate life tables (\emph{Wild primates}), the births at each age are the survivors times their fertility, $b(x)=L(x)\,m(x)$, with $L(x)$ being person-years lived, %capturing the survivorship averaged over the year
% and the birth hazard follows from equation~\eqref{eq:b1d1-hazard}. %Because survival enters these births, part of the rise of the birth hazard reflects mortality. 
% The tables also report the offspring born at each age, but we did not compute the hazard from these counts directly, because the number of females observed at each age depends on when each study ran, on immigration and on censoring, not only on survival.

For the primate life tables (\emph{Wild primates}), the births at each age are the survivors times their fertility, $b(x)=L(x)\,m(x)$, with $L(x)$ the person-years lived, and the birth hazard follows from equation~\eqref{eq:b1d1-hazard}. The tables also report the offspring born at each age, but we did not compute the hazard from these counts directly, because the number of females observed at each age depends on when each study ran, on immigration and on censoring, not only on survival.

For every species, we smoothed the log birth hazard and the log death hazard with a P-spline\cite{rizzi2015efficient} fitted to the counts at every age with data, on the complementary log-log scale, so that the fitted curve is the log hazard. A Bayesian information criterion chose the smoothness of each curve, and the bands are pointwise 95\% intervals. For humans, we used one cohort, Swedish women born in 1900, with births from the HFD and deaths and exposures from the HMD at ages 0 to 85\cite{hfd_database,hmd_database}, and smoothed both hazards in the same way.

Births combine survival and fertility, explicitly in the primate life tables and implicitly in the human cohorts, where only women alive at age $x$ give birth at that age, so that $b(x)=N_0\,l(x)\,m(x)$ for a closed cohort of $N_0$ women\cite{baudisch2026fertility}. Could the exponential rise of the birth hazard then be a shadow of the death hazard? Because $\mathrm{d}\log l(x)/\mathrm{d}x=-\mu(x)$ and $\mathrm{d}\log B(x)/\mathrm{d}x=-\bar{h}(x)$, the log derivative of equation~\eqref{eq:b1d1-hazard} gives
\begin{equation}
\frac{\mathrm{d}}{\mathrm{d}x}\log\bar{h}(x)=\frac{\mathrm{d}}{\mathrm{d}x}\log m(x)+\bar{h}(x)-\mu(x).
\label{eq:b1d1-slope-survival}
\end{equation}
In other words, the slope of the log birth hazard equals the relative change in age-specific fertility plus the difference between the birth and death hazards. Notably, mortality enters only through its level, not through its slope. In the matched human cohorts, the median death hazard stays around 0.002 between ages 20 and 45, whereas the median birth hazard rises from about 0.04 to 0.8 over the same ages (Fig.~\ref{fig:hazards}a). Against a slope near 0.1, the term $-\mu(x)$ is therefore negligible, and survival leaves the slope of the human birth hazard almost unchanged. Yet, in the wild primates, adult mortality is much higher, and at reproductive ages their death hazard reaches the same order of magnitude as their birth hazard (Fig.~\ref{fig:species}). For them, mortality cannot be set aside, which is why we read their hazards for shape rather than slope.

% -------------------------------------------------------------
\subsection*{Hamilton's formalism and its mathematical relationship to the B1D1 framework}
% -------------------------------------------------------------

Hamilton's indicators of the force of selection on survival and on reproduction at age $x$ are\cite{hamilton1966moulding,baudisch2005hamilton}
\[
H^{\dagger}(x)=\frac{1}{T}\int_x^{\omega}e^{-ru}\,l(u)\,m(u)\,\mathrm{d}u ,
\qquad
H^{*}(x)=\frac{1}{T}\,e^{-rx}\,l(x),
\]
where $r$ is the intrinsic growth rate of the population, $T$ the generation time, $l(x)$ the probability of surviving from birth to age $x$ and $m(x)$ the maternity function. Hamilton derived these indicators for a stable population, and we apply them to the schedules of each cohort.

For a closed cohort of $N_0$ women, the children born at maternal age $x$ are $b(x)=N_0\,l(x)\,m(x)$\cite{baudisch2026fertility}. If the population neither grows nor shrinks, $r=0$, $H^{\dagger}(x)$ is proportional to the children left to be born, $B(x)$ (equation~\eqref{eq:b1d1-Bx}), and thus to the B1D1 survival function $S(x)$ (equation~\eqref{eq:b1d1-survival}). Hence,
\[
-\frac{\mathrm{d}}{\mathrm{d}x}\log H^{\dagger}(x)=-\frac{\mathrm{d}}{\mathrm{d}x}\log S(x)=\bar{h}(x).
\]
Analogously, $-\mathrm{d}\log H^{*}(x)/\mathrm{d}x=-\mathrm{d}\log l(x)/\mathrm{d}x$, the death hazard. In other words, the birth hazard captures how fast selection on survival weakens with age, and the death hazard captures how fast selection on reproduction weakens. If both hazards share the same Gompertz slope, these two rates of weakening accelerate with age at the same pace. Because the sex ratio at birth cancels in $S(x)$, the link holds for all births as long as this ratio does not change with maternal age.

The link extends to populations that grow or shrink. In a stable population $b_r(x)=e^{-rx}l(x)m(x)$ are the births discounted by population growth, $B_r(x)=\int_x^{\omega}b_r(u)\,\mathrm{d}u$ the discounted births still to come and $\bar{h}_r(x)=b_r(x)/B_r(x)$ is the birth hazard of the discounted births, which equals $\bar{h}(x)$ when $r=0$. Because $B_r(x)=e^{-rx}l(x)v(x)$, with $v(x)$ Fisher's reproductive value\cite{fisher1930genetical}, the birth hazard can be expressed as 
\begin{equation}
\bar{h}_r(x)=m(x)/v(x)
\label{eq:b1d1-hrx_mx_vx}.
\end{equation}
Equation~\eqref{eq:b1d1-hrx_mx_vx} emphasises that the birth hazard captures the relative value of current to future reproduction, which is key to optimising life history strategies\cite{baudisch2008inevitable}.

To link the B1D1 expressions for stable populations to Hamilton's indicators, we further consider the ratio
\[
H^{\dagger}(x)/H^*(x)=v(x).
\]
Notably, this relative strength of selection on mortality versus fertility equals Fisher's reproductive value. The hazard of birth~\eqref{eq:b1d1-hrx_mx_vx} then implies that reproductive value is $v(x)=m(x)/\bar{h}_r(x)$, such that $H^{\dagger}/H^*=m(x)/\bar{h}_r(x)$. Multiplying Hamilton's indicators by the rates they act on gives
\begin{equation}
\frac{\mu(x)H^{\dagger}(x)}{m(x)H^{*}(x)}=\frac{H_p^{\dagger}(x)}{H_p^{*}(x)}=\frac{\mu(x)}{\bar{h}_r(x)},
\label{eq:selection-ratio}
\end{equation} 
where $\mu(x)$ is the death hazard. Equation~\eqref{eq:selection-ratio} captures the force of selection on a proportional  change in mortality at age $x$ (denoted by subscript $p$) as $\mu(x)H^{\dagger}(x)=H^{\dagger}_p(x)$, and in reproduction as $m(x)H^{*}(x)=H^{*}_p(x)$, which has been suggested as a meaningful alternative to Hamilton's additive parameterisation\cite{baudisch2005hamilton}. The relative level of the death to the birth hazard thus measures the relative strength of selection at age $x$, that is, how strongly selection acts on survival relative to reproduction at age $x$, when mutations affect vital rates proportionally.

Taking relative derivatives with respect to age, we get
\begin{equation}
\frac{\mathrm{d}}{\mathrm{d}x}\log H^{\dagger}_p(x)-\frac{\mathrm{d}}{\mathrm{d}x}\log H^{*}_p(x)=\frac{\mathrm{d}}{\mathrm{d}x}\log \mu(x)-\frac{\mathrm{d}}{\mathrm{d}x}\log \bar{h}_r(x).
\label{eq:selection-ratio-p}
\end{equation} 
If the hazards rise exponentially at the same pace, then the right-hand side equals zero, which implies the relative strength of selection must stay the same over age. If the forces of selection maintain a fixed balance over age such that the left-hand side equals zero, then the relative changes in the hazards must balance, which implies that both hazards change at the same pace at every age. Thus, over a range of ages, the two hazards rise with the same slope if, and only if, this relative strength of selection does not change across those ages.

A shared slope therefore means balanced forces of selection, and balanced forces of selection mean shared slopes. For the observed death hazard, this balance concerns its senescent component, because the Makeham term is constant over age and acts like a population discount factor. The relationship does not imply the exponential form itself, which comes from the data. But one may say that this identity serves as evolution's pacemaker.

The link between $H^{\dagger}(x)$ and the observed birth hazard holds exactly for $r=0$; otherwise it applies to the discounted births. When $r\neq0$, the force of selection on reproduction declines at the rate $\mu(x)+r$, and this constant term acts like the Makeham component, so it leaves the Gompertz slope of the death hazard unchanged. On the side of births, discounting weighs later births by $e^{-rx}$ and so changes the slope of the log birth hazard. To check how close the matched cohorts come to $r=0$, we calculated each cohort's intrinsic growth rate from Lotka's equation, using its fertility rates from the HFD, its survival from the HMD and a sex ratio at birth of 1.05 males per female. Among the 202 matched cohorts with survival observed from birth, the median growth rate is $-0.001$ per year, and 84\% lie within $\pm0.01$. In these cohorts, discounting changes the slope of the log birth hazard between ages 20 and 45 by a median of 0.001 in absolute value, and by at most 0.004, below the margin of the equivalence test.

Beyond this specific application, equation~\eqref{eq:selection-ratio} is an identity, which holds at every age for any schedules of birth and death and assumes neither optimality nor trade-offs. It couples mortality to the relative value of current to future reproduction through the birth hazard~\eqref{eq:b1d1-hrx_mx_vx} as $\mu(x)v(x)/m(x)$. This ratio is central for evolutionary theories of ageing and life history theory. For example, it helps to determine an optimal life history strategy (ref.~\citenum{baudisch2008inevitable}, equation 1.19), to detect senescence as a declining reproductive value with age (ref.~\citenum{baudisch2008inevitable}, equation 1.7), and to condition whether selection pressure on the death hazard may rise with age (ref.~\citenum{baudisch2005hamilton}, equation 7).  

Overall, our formal evolutionary argument holds for any species where survival and reproduction can meaningfully be defined, including single-celled organisms. If their evolution favoured shared laws of birth and death, then cells within multicellular organisms may follow shared laws as well, although constrained by the larger body. This speculation is left for future investigation.

% ============================================================
% DATA AND CODE AVAILABILITY
% ============================================================

% -------------------------------------------------------------
\subsection*{Data availability}
% -------------------------------------------------------------
Birth counts are available from the Human Fertility Database, and death counts and exposures from the Human Mortality Database. Both databases are freely accessible after registration. We downloaded the data on 25 October 2026. The life tables of the wild primates are available from Dryad (\nolinkurl{https://doi.org/10.5061/dryad.v28t5}).

% -------------------------------------------------------------
\subsection*{Code availability}
% -------------------------------------------------------------
All code needed to reproduce the analyses and figures is available on GitHub 
\begin{center}
    \nolinkurl{https://github.com/B1D1/ExponentialHazard}
\end{center}
% and archived on Zenodo (Required only when it gets published)
% \begin{center}
%     \textcolor{red}{\nolinkurl{[Placeholder: Get-Zenodo-DOI]}}
% \end{center}
% ============================================================
% ACKNOWLEDGEMENTS AND DECLARATIONS
% ============================================================

\section*{Acknowledgements}
We thank Trifon Missov and Ryohei Mogi for their work on earlier stages of this project.
% -------------------------------------------------------------
\paragraph*{Funding:}
% -------------------------------------------------------------
This work was funded by the European Union (ERC, Born Once – Die Once, Grant agreement ID 101043983). Views and opinions expressed are however those of the authors only and do not necessarily reflect those of the European Union or the European Research Council Executive Agency. Neither the European Union nor the granting authority can be held responsible for them.

% -------------------------------------------------------------
\paragraph*{Author contributions (CRediT):}
% -------------------------------------------------------------

\textbf{Conceptualization:} A.B., P.V.C., S.C.P.;
%\textbf{Data curation:} Author Name(s). 
\textbf{Formal analysis:} S.C.P., A.B., P.V.C.;
\textbf{Funding acquisition:} A.B.;
%\textbf{Investigation:} Author Name(s). 
\textbf{Methodology:} A.B., P.V.C., S.C.P.;
\textbf{Project administration:} A.B.;
%\textbf{Resources:} Author Name(s). 
\textbf{Software:} S.C.P.;
\textbf{Supervision:} A.B.;
%\textbf{Validation:} . 
\textbf{Visualization:} P.V.C., S.C.P.;
\textbf{Writing -- original draft:} A.B.;
\textbf{Writing -- review \& editing:} A.B., P.V.C., S.C.P.

% -------------------------------------------------------------
\paragraph*{Competing interests:} 
% -------------------------------------------------------------
The authors declare no competing interests.

% -------------------------------------------------------------
\section*{Additional information}
% -------------------------------------------------------------

\begin{itemize}[nosep]
    \item Correspondence and requests for materials should be addressed to Annette Baudisch.
    \item Supplementary Information is available for this paper. 
\end{itemize}

% ============================================================
% Extended Data
% ============================================================

\section*{Extended Data}

\setcounter{figure}{0}
\renewcommand{\figurename}{Extended Data Fig.}
\setcounter{table}{0}
\renewcommand{\tablename}{Extended Data Table}

\begin{table}[htb!]
    \centering
    \caption{\label{tab:ed-data} \textbf{Populations and cohorts analysed.}
    For each population of the Human Fertility Database, the birth cohorts with complete fertility schedules (ages 12--55), their number ($n$) and their births; the cohorts with complete schedules for every birth order (first to fifth and higher); and the cohorts matched with female cohort mortality from the Human Mortality Database, observed from ages 30 to 85, over which their Gompertz slopes are fitted (Methods). Dashes, population not included in that analysis. Cohort ranges contain every cohort between the first and the last.}
    \renewcommand{\arraystretch}{1.3}
    \resizebox{\textwidth}{!}{\begin{tabular}{lrrrrrrr}
        \hline
         & \multicolumn{3}{c}{All births} & \multicolumn{2}{c}{Births by order} & \multicolumn{2}{c}{Matched with mortality} \\
        Population & Cohorts & $n$ & Births (millions) & Cohorts & $n$ & Cohorts & $n$ \\
        \hline
        Austria & 1939--1967 & 29 & 3.0 & -- & -- & -- & -- \\
        Belarus & 1952--1962 & 11 & 1.7 & 1952--1962 & 11 & -- & -- \\
        Belgium & 1935--1966 & 32 & 4.2 & -- & -- & 1935--1938 & 4 \\
        Bulgaria & 1935--1965 & 31 & 3.8 & 1935--1965 & 31 & -- & -- \\
        Canada & 1909--1967 & 59 & 21.6 & 1932--1967 & 36 & 1909--1937 & 29 \\
        Czechia & 1938--1965 & 28 & 4.2 & 1938--1965 & 28 & -- & -- \\
        Denmark & 1904--1969 & 66 & 4.8 & 1956--1969 & 14 & 1904--1939 & 36 \\
        East Germany & 1944--1961 & 18 & 3.8 & -- & -- & -- & -- \\
        England and Wales & 1926--1966 & 41 & 29.3 & -- & -- & 1926--1936 & 11 \\
        Estonia & 1947--1968 & 22 & 0.5 & 1947--1968 & 22 & -- & -- \\
        Finland & 1927--1968 & 42 & 3.0 & -- & -- & 1927--1938 & 12 \\
        France & 1934--1967 & 34 & 28.1 & -- & -- & 1934--1938 & 5 \\
        Hungary & 1938--1964 & 27 & 4.0 & 1940--1964 & 25 & -- & -- \\
        Iceland & 1948--1968 & 21 & 0.1 & -- & -- & -- & -- \\
        Ireland & 1958--1966 & 9 & 0.6 & 1958--1966 & 9 & -- & -- \\
        Italy & 1942--1967 & 26 & 19.0 & -- & -- & -- & -- \\
        Japan & 1935--1968 & 34 & 56.7 & 1956--1968 & 13 & 1935--1938 & 4 \\
        Lithuania & 1947--1964 & 18 & 0.9 & 1958--1964 & 7 & -- & -- \\
        Netherlands & 1938--1967 & 30 & 6.4 & 1938--1967 & 30 & -- & -- \\
        Northern Ireland & 1962--1966 & 5 & 0.1 & -- & -- & -- & -- \\
        Norway & 1955--1968 & 14 & 0.9 & 1955--1968 & 14 & -- & -- \\
        Poland & 1959--1967 & 9 & 5.0 & 1959--1967 & 9 & -- & -- \\
        Portugal & 1928--1968 & 41 & 6.6 & 1947--1968 & 22 & 1928--1938 & 11 \\
        Scotland & 1933--1966 & 34 & 2.6 & -- & -- & 1933--1936 & 4 \\
        Slovakia & 1938--1958 & 21 & 1.8 & 1938--1958 & 21 & -- & -- \\
        Spain & 1910--1967 & 58 & 33.1 & 1963--1967 & 5 & 1910--1937 & 28 \\
        Sweden & 1879--1968 & 90 & 9.8 & 1958--1968 & 11 & 1879--1938 & 60 \\
        Switzerland & 1920--1968 & 49 & 4.3 & -- & -- & 1920--1938 & 19 \\
        Taiwan & 1964--1968 & 5 & 1.8 & 1964--1968 & 5 & -- & -- \\
        United States & 1921--1968 & 48 & 182.1 & 1921--1968 & 48 & 1921--1938 & 18 \\
        West Germany & 1944--1961 & 18 & 12.6 & -- & -- & -- & -- \\
        \hline
        \textbf{All} (31, 19, 13 populations) & 1879--1969 & 970 & 456.4 & 1921--1969 & 361 & 1879--1939 & 241 \\
        \hline
    \end{tabular}}
\end{table}

\begin{figure}[htb!]
    \centering
    \includegraphics[width=\textwidth]{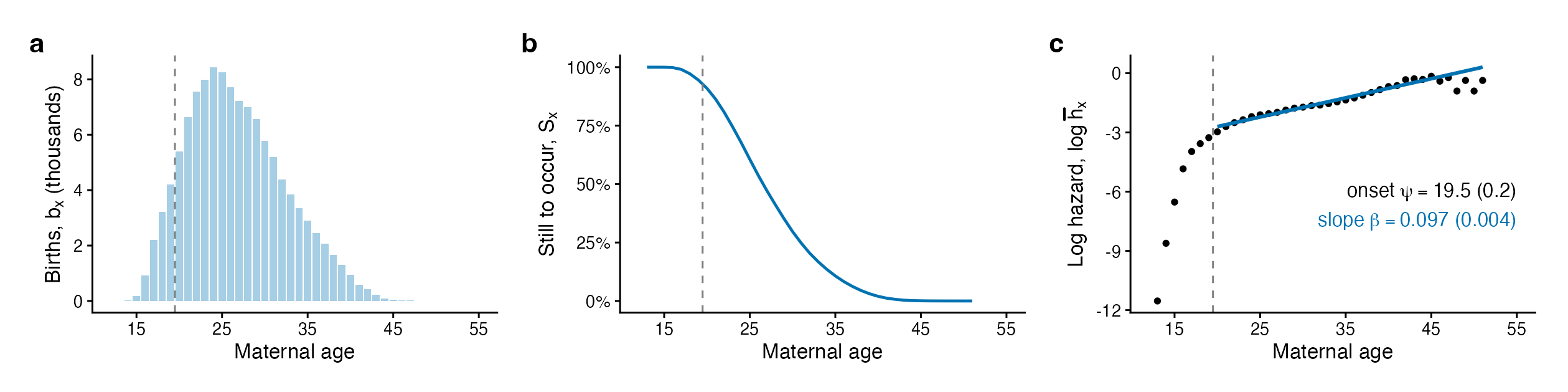}
    \caption{\textbf{Construction of the Born Once, Die Once birth hazard.}
    Women born in Sweden in 1950. \textbf{a}, Births $b_x$ by maternal age. \textbf{b}, Share of children left to be born, $S_x=B_x/B$, which forms the risk set of the hazard. \textbf{c}, Log birth hazard (points) and segmented fit after onset (line), with $\psi$ and $\beta$ (standard errors in parentheses). Dashed lines mark $\psi$.}
    \label{fig:ed-b1d1}
\end{figure}

\begin{figure}[htb!]
    \centering
    \includegraphics[width=\textwidth]{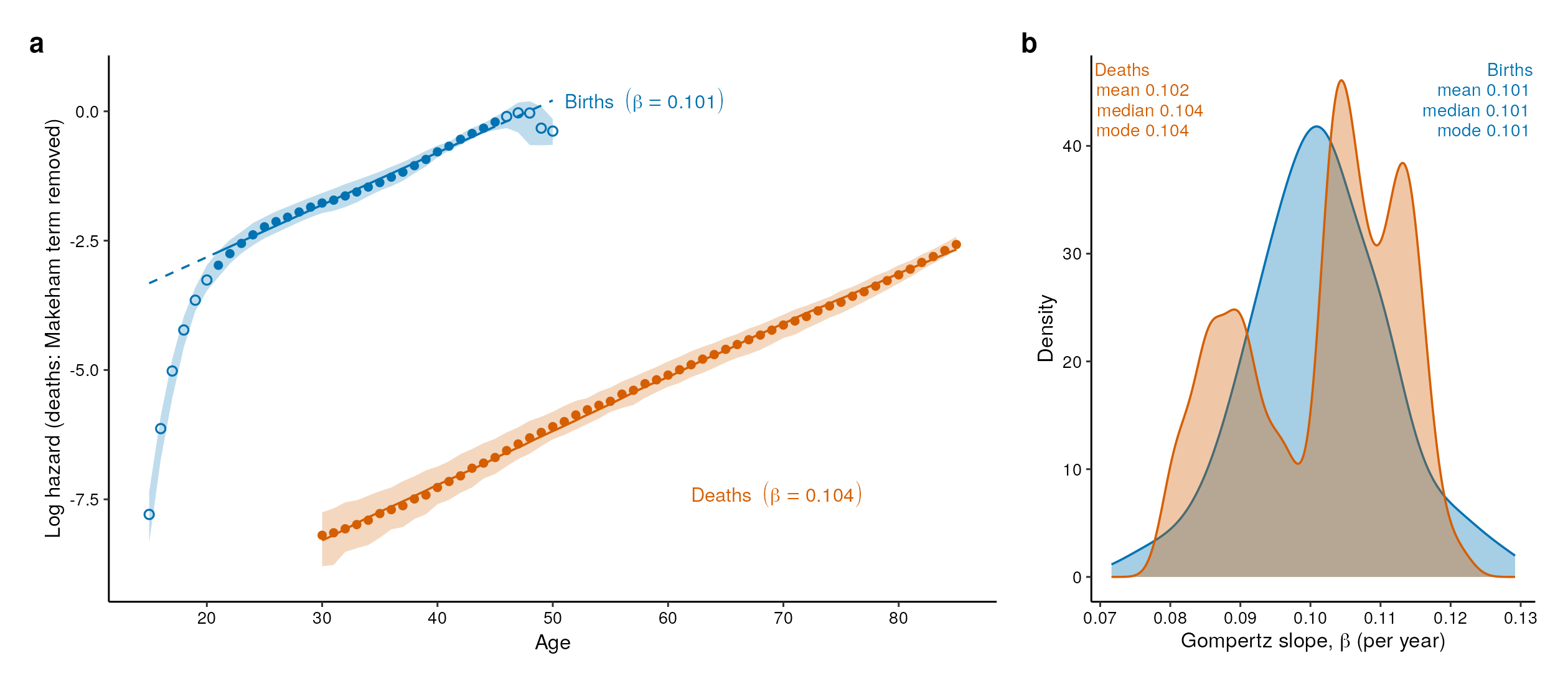}
    \caption{\textbf{Fitted Gompertz slopes of births and deaths.}
    \textbf{a}, Median log birth hazard (blue) and median log death hazard without the Makeham component (orange; observed hazard times the fitted share of senescent deaths) across the 241 matched cohorts; bands, interquartile ranges. Lines, Gompertz lines with the median fitted level and slope; the birth line is dashed outside the ages from the median onset to 45. \textbf{b}, Distribution of the fitted Gompertz slopes for births (segmented regression) and deaths (Gompertz--Makeham fits to ages 30--85).}
    \label{fig:ed-mort}
\end{figure}

\begin{figure}[htb!]
    \centering
    \includegraphics[width=\textwidth]{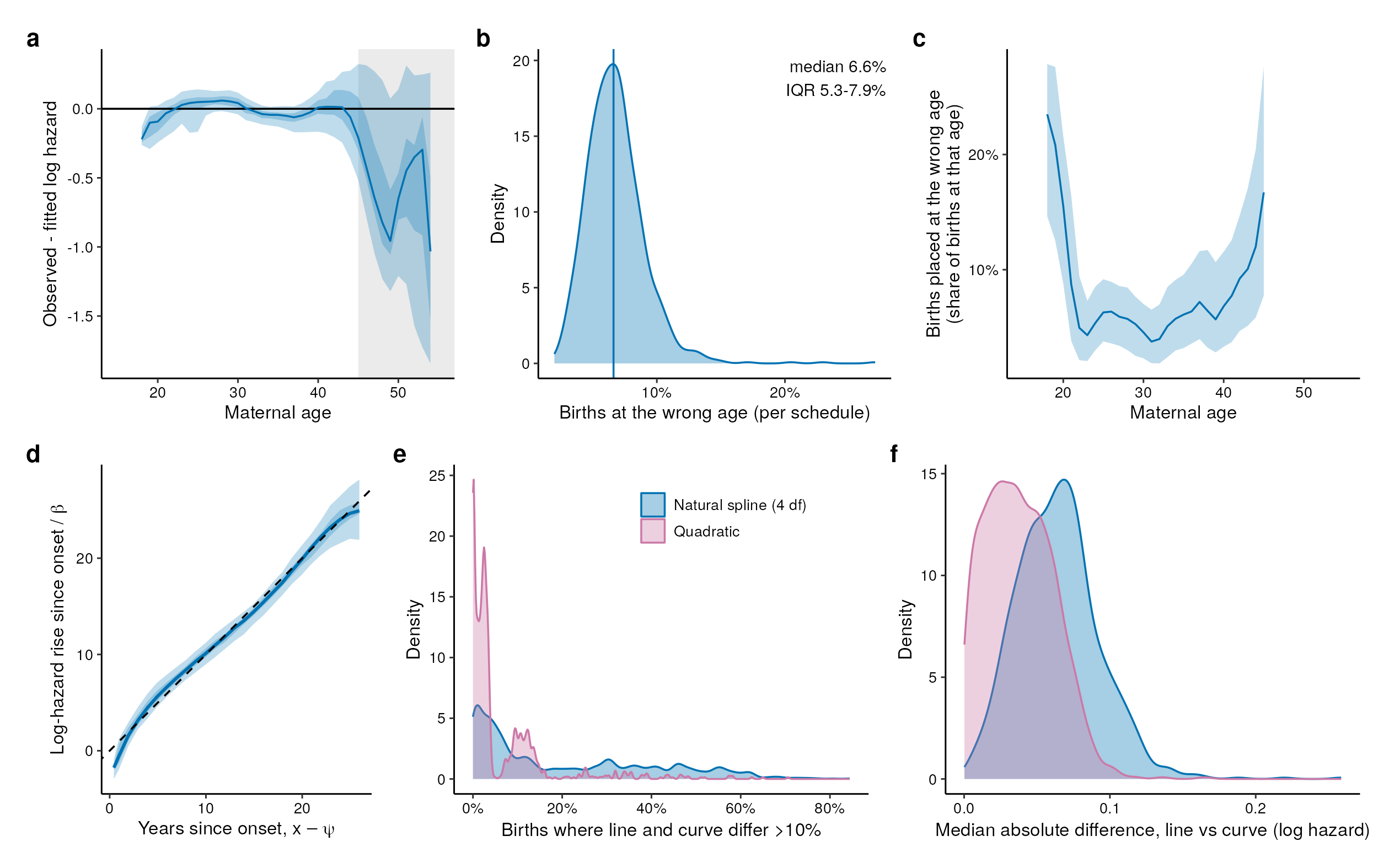}
    \caption{\textbf{Fit and linearity of the post-onset birth hazard.}
    \textbf{a}, Observed minus fitted log birth hazard after onset, all 970 schedules; line, median; bands, 50\% and 90\% ranges; shading marks ages above 45. \textbf{b}, Share of post-onset births up to age 45 placed at the wrong age, $\tfrac{1}{2}\sum_x |\hat{b}_x - b_x| / \sum_x b_x$; vertical line, median. \textbf{c}, Absolute difference between fitted and observed births at each age, as a share of the births at that age; line, median; band, interquartile range. \textbf{d}, Schedules aligned at their onset $\psi$, with the rise in log hazard since onset divided by each schedule's $\beta$. Under an exponential hazard, every schedule lies on the dashed 45-degree line; line and bands as in \textbf{a}. \textbf{e}, \textbf{f}, Comparison of the Gompertz line with a natural spline (4 degrees of freedom; blue) and a quadratic (pink) fitted to the same ages. \textbf{e}, Share of post-onset births at ages where line and curve differ by more than 10\%. \textbf{f}, Median absolute difference in log hazard over the central 95\% of post-onset births.}
    \label{fig:ed-fit}
\end{figure}

\begin{figure}[htb!]
    \centering
    \includegraphics[width=\textwidth]{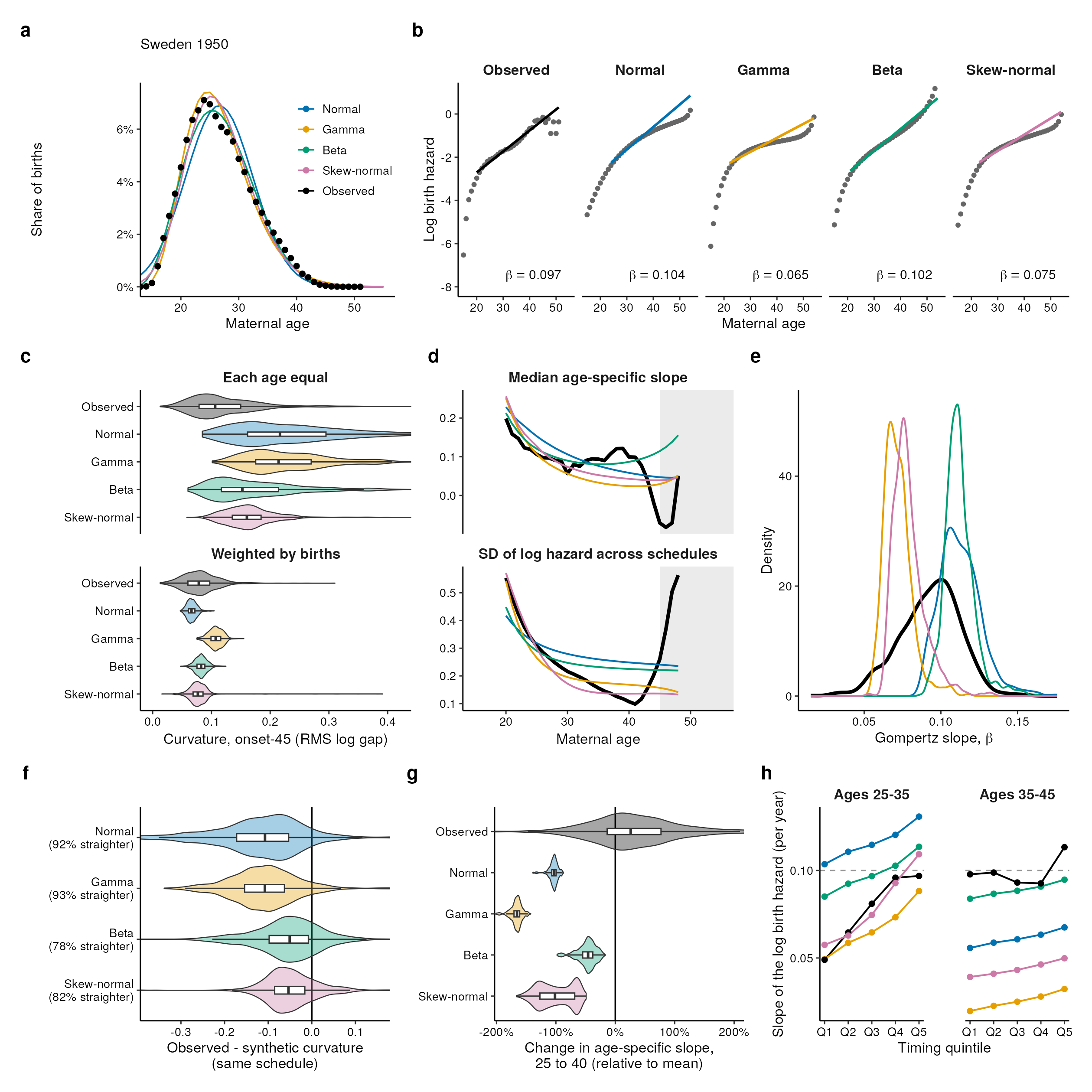}
    \caption{\textbf{Moment-matched hump-shaped schedules do not reproduce the exponential rise.}
    For each of the 970 schedules (945 for the skew-normal), four synthetic schedules (truncated normal, gamma, beta and skew-normal) match the observed ages, total births, and mean and standard deviation of age at birth (and skewness, for the skew-normal); each was analysed in the same way as the data (Methods). Colours follow the key in \textbf{a}. \textbf{a}, Observed and synthetic births for Sweden, 1950 cohort. \textbf{b}, Observed and synthetic log birth hazards (points) and segmented fits (lines), with $\beta$. \textbf{c}, Curvature of the post-onset log hazard up to age 45 (root-mean-square difference from a flexible curve), with ages weighted equally (top) or by births (bottom). \textbf{d}, Median age-specific slope (top) and standard deviation of the log hazard across schedules (bottom); black, observed. \textbf{e}, Distribution of $\beta$; black, observed. \textbf{f}, Observed minus synthetic curvature for each observed schedule and its synthetic counterpart, each age weighted equally; negative values mean the observed hazard is straighter, and percentages give the share of such schedules. \textbf{g}, Change in the age-specific slope between ages 25 and 40, relative to its mean; vertical line, no change. \textbf{h}, Slope of the log birth hazard over ages 25--35 and 35--45, median by quintile of the observed mean age at birth; dashed line, 0.1.}
    \label{fig:ed-nulls}
\end{figure}

\begin{figure}[htb!]
    \centering
    \includegraphics[width=\textwidth]{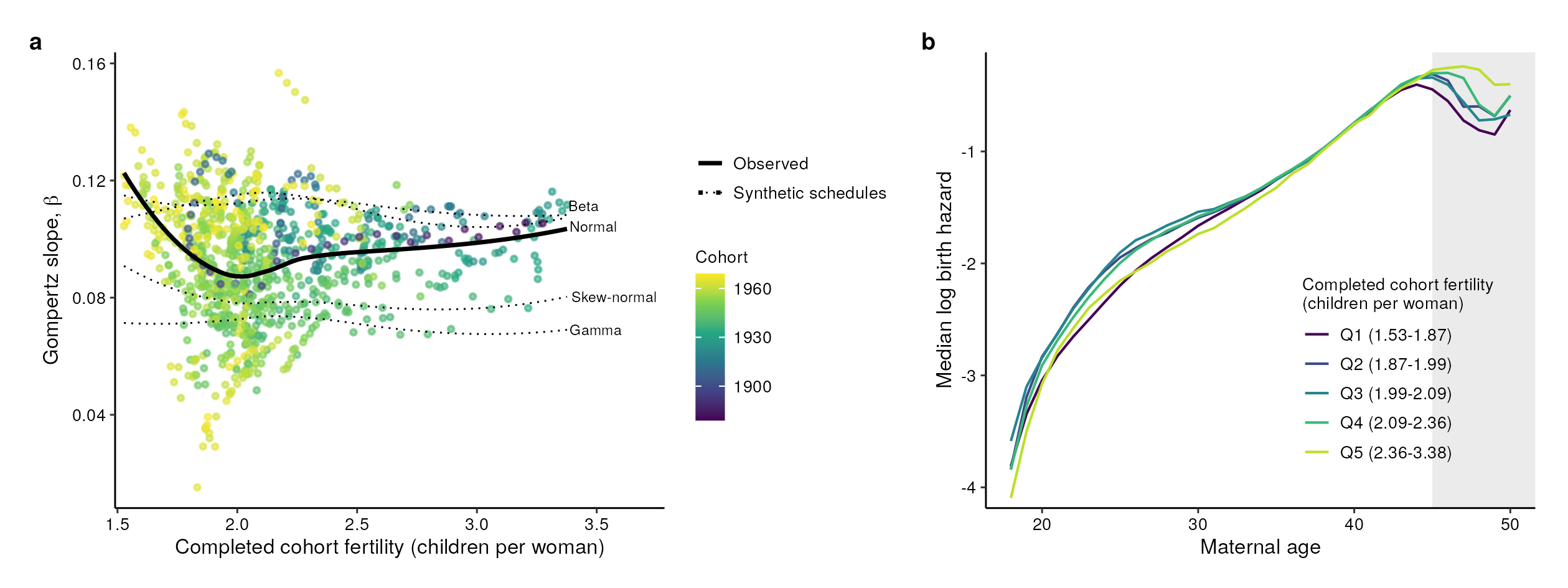}
    \caption{\textbf{The slope of the birth hazard depends little on completed fertility (quantum).}
    \textbf{a}, $\beta$ against completed cohort fertility for each schedule, coloured by birth cohort. Solid line, local regression; dotted lines, the same for each family of synthetic schedules (Extended Data Fig.~\ref{fig:ed-nulls}). \textbf{b}, Median log birth hazard by quintile of completed cohort fertility; shading marks ages above 45.}
    \label{fig:ed-ccf}
\end{figure}

\begin{figure}[htb!]
    \centering
    \includegraphics[width=\textwidth]{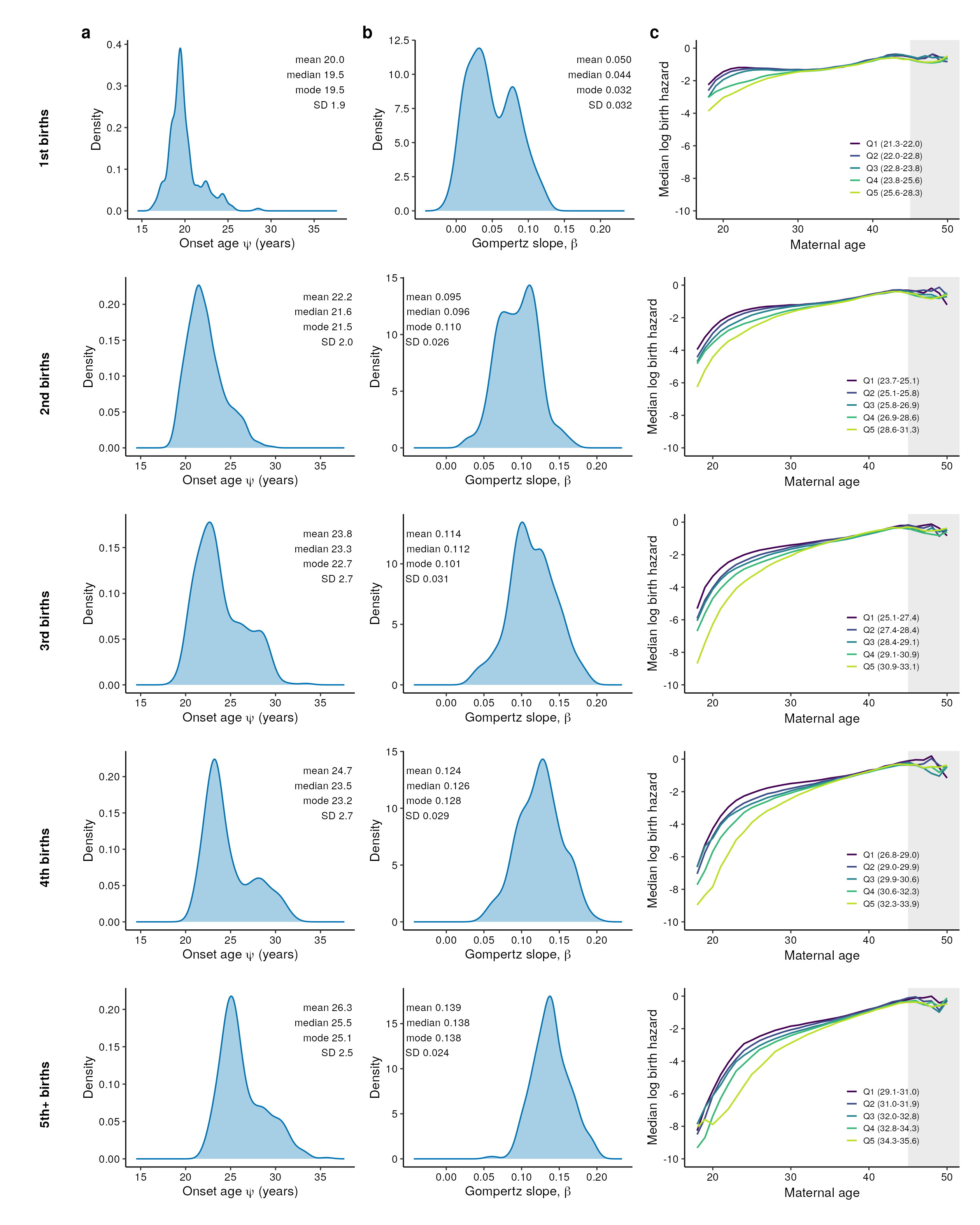}
    \caption{\textbf{The Gompertz phase of the birth hazard by birth order.}
    Rows, birth orders, each analysed as its own schedule, in 361 cohorts from 19 populations (cohorts 1921--1969). \textbf{a}, Distribution of the onset age $\psi$. \textbf{b}, Distribution of $\beta$. \textbf{c}, Median log birth hazard by quintile of mean age at birth of that order; shading marks ages above 45.}
    \label{fig:ed-order}
\end{figure}

% ============================================================
% ============================================================
% MATERIAL FOR THE SUPPLEMENTARY INFORMATION
% ============================================================
% ============================================================
\clearpage

\setcounter{page}{1}
\renewcommand{\thepage}{S\arabic{page}}

\section*{Supplementary Information}
% -------------------------------------------------------------
\subsection*{Supplementary Note. Fit of the Gompertz model and comparison with synthetic schedules}
% -------------------------------------------------------------
 
The main text summarises two checks on the post-onset birth hazard, its fit to the Gompertz model and its comparison with synthetic schedules of the same timing (Methods, \emph{Linearity after onset} and \emph{Synthetic schedules}). Here we report both in full. Translated back into births, the Gompertz fit places about 3\% of a cohort's post-onset births at the wrong age (Extended Data Fig.~\ref{fig:ed-fit}a--d). In other words, about 97 in every 100 post-onset births fall at the ages where the Gompertz model expects them. Line and curve even differ by more than 10\% at ages that hold a median of 12\% of post-onset births for the alternative spline and 2.5\% for the quadratic fit (Extended Data Fig.~\ref{fig:ed-fit}e,f).

The hazards of the synthetic schedules (Methods) rise too, but with slopes that depend on the distribution, from 0.071 for the gamma to 0.111 for the truncated normal and beta, whereas the observed slopes of all 970 schedules centre on 0.094 (Extended Data Fig.~\ref{fig:ed-nulls}e).

The observed slope thus falls within the range of the synthetic slopes, so the slope alone does not set the observed schedules apart. Yet, the synthetic slopes lose the match with mortality. With them in place of the observed slopes, none of the four families matches the death hazards under the equivalence test ($P\ge0.179$; Methods).

The shape of the hazard also sets the observed schedules apart. Extended Data Fig.~\ref{fig:ed-nulls}c,f shows the curvature behind the share of 78\% to 93\% of cohorts, depending on the distribution, in which the observed hazard is straighter than its synthetic counterparts. Extended Data Fig.~\ref{fig:ed-nulls}d,g shows the bending in the age-specific slope. Between ages 25 and 40, the slope of the synthetic hazards falls steeply, on average by about its own mean, whereas the observed slope rises slightly.

The difference persists at the ages where the hazards of early and late childbearers converge (Fig.~\ref{fig:timing}b,c). After age 35, the observed slope stays between 0.09 and 0.11 across quintiles of the mean age at birth. The synthetic slopes also change little across quintiles, by about 0.01, but they are lower, with medians of 0.03 to 0.09 (Extended Data Fig.~\ref{fig:ed-nulls}h). Schedules with the same timing and spread therefore do not reproduce the slope near 0.1 that the observed hazards share after age 35.

\end{document}